\def\mycmd{2}
\if\mycmd1
\documentclass[12pt,draftclsnofoot,onecolumn]{IEEEtran}
\else 
\documentclass[journal]{IEEEtran}
\fi

\IEEEoverridecommandlockouts

\usepackage{cite}
\usepackage{amssymb,amsfonts}
\usepackage{mathrsfs}
\usepackage{graphicx}
\usepackage{textcomp}
\usepackage{xcolor}
\usepackage{verbatim}
\usepackage{mathtools} 
\usepackage{amsmath}

\usepackage{algorithm}
\usepackage{algpseudocode}

\usepackage{amsthm}

\usepackage{multirow}
\usepackage{tabularx}
\usepackage{lipsum}
\usepackage{epsfig}
\usepackage[labelsep=period]{caption}
\usepackage{subcaption}

\DeclareMathOperator*{\argmin}{arg\,min}

\def\BibTeX{{\rm B\kern-.05em{\sc i\kern-.025em b}\kern-.08em
    T\kern-.1667em\lower.7ex\hbox{E}\kern-.125emX}}
\begin{document}

\title{Large Multimodal Model-based V2X Communication with Quantized Feature Enhancement}

\author{\IEEEauthorblockN{Hyunsoo Kim$^{*},~\IEEEmembership{Student Member,~IEEE}$, Seokhyun Jeong$^{*}$,~\IEEEmembership{Student Member,~IEEE},\if\mycmd2 \\ \fi Byungju Lee$^{\dagger}$,~\IEEEmembership{Member,~IEEE}, \if\mycmd1 \\ \fi and Byonghyo Shim$^{*}$,~\IEEEmembership{Fellow,~IEEE}}\\
\IEEEauthorblockA{$^{*}$Seoul National University, Seoul, Republic of Korea\\
$^{\dagger}$Incheon National University, Incheon, Republic of Korea \\
Email: $^{*}$\{hskim, shjeong\}@islab.snu.ac.kr, $^{\dagger}$bjlee@inu.ac.kr, $^{*}$bshim@snu.ac.kr}
    \thanks{Copyright (c) 20xx IEEE. Personal use of this material is permitted. However, permission to use this material for any other purposes must be obtained from the IEEE by sending a request to pubs-permissions@ieee.org.}
     \thanks{
     This work was supported by Institute of Information \& communications Technology Planning \& Evaluation (IITP) under the artificial intelligence semiconductor support program to nurture the best talents (IITP-2023-RS-2023-00256081) and ITRC (Information Technology Research Center) grant funded by the Korea government (MSIT) (IITP-2026-RS-2023-00259061), and the National Research Foundation of Korea (NRF) grant funded by the Korea government (MSIT) (2022M3C1A3099336).
     
     A part of this work was presented at IEEE ICC Workshops, Montreal, Canada, June 8-12, 2025 \cite{ICCws}. (\textit{Corresponding author: Byungju Lee}.)
     
     H. Kim, S. Jeong, and B. Shim are with the Institute of New Media and Communications, Seoul National University, Seoul 08826, Republic of Korea (e-mail: \{hskim, shjeong\}@islab.snu.ac.kr, bshim@snu.ac.kr). 
     
     H. Kim is currently a Staff Engineer with Samsung Electronics, System LSI, Republic of Korea (e-mail: hsoo94.kim@samsung.com).
     
     B. Lee is with the Department of Information and Telecommunication Engineering, Incheon National University, Incheon 22012, Republic of Korea (e-mail: bjlee@inu.ac.kr).
    }
}
\maketitle

\vspace{-1cm}

\begin{abstract}
Recent advances in large multimodal models (LMMs) have significantly enhanced the integration of vehicle-to-everything (V2X) communication systems with diverse sensing data, such as RGB images and LiDAR point clouds.
In this paper, we propose a novel quantized feature-enhanced LMM framework for V2X communications (QF-LMMV2X).
The key idea of QF-LMMV2X is to use a state-of-the-art LMM to interpret vehicular sensing data and then generate control commands for vehicular tasks.
To reduce sensing data feedback overhead, vehicular user equipment (VUE) captures multimodal sensing data, extracts high-level task-relevant features, and transmits compact representations to a roadside unit (RSU).
In particular, we propose a foreground–background separation (FBS) technique that transmits decision-making foreground objects more frequently than background information, reducing the feedback overhead by more than 60\%.
The RSU processes these features with the LMM to produce accurate and efficient control decisions for diverse vehicular tasks.
Our extensive simulation results show that QF-LMMV2X improves the precision of car accident prediction by more than 25\% compared to conventional collision avoidance systems and increases the average vehicle speed by up to 54\% compared to conventional traffic control schemes.

\end{abstract}

\if\mycmd1 \newpage \else \fi

\section{Introduction}
Recently, large language models (LLMs) such as GPT-4o and Gemini have demonstrated remarkable achievements in various applications, including natural language processing (NLP), chatbots, and content creation (image, video, and music).
The impressive capabilities of LLMs have extended beyond language-oriented tasks to embrace diverse modalities such as images, videos, and audio.
By leveraging multimodal sensing information, large multimodal models (LMMs) can conduct in-depth analyses of real-world phenomena and thus handle complex and diverse tasks of autonomous devices (e.g., humanoid robots, drones, and factory machinery) \cite{bang2023multitask,huang2022multi}.
In accordance with this trend, vehicles are evolving from simple \textit{`machines'} into intelligent \textit{`computers on wheels'} that can process data collected from various sensors, including ultra-high-definition cameras, inertial measurement units, LiDAR, radars, and ultrasonic sensors \cite{du2014effective,9758642,8330044,lee2023towards,kim2024transformer,kim2024role}.
Using rich sensing information from vehicles, LMMs can support a wide range of autonomous vehicular services and applications, such as autonomous driving, car accident prediction, and vehicle platooning.

To fully harness the capability of the LMM, a communication infrastructure needs to support rapid exchange of sensing data, status updates, and decision-making information.
In a vehicle-to-everything (V2X) infrastructure, for instance, vehicular user equipment (VUE) transmits the sensing information and internal status to the roadside unit (RSU). Using this information, the RSU analyzes the surrounding road environment to make an appropriate vehicle decision.
Recently, several works have been proposed to integrate sensing technologies with V2X communications \cite{autonomous,li2019platoon,trafficsign,7786130}.
In \cite{autonomous}, cooperative sensing-based V2X communication has been proposed to improve autonomous driving.
In \cite{li2019platoon}, a platooning control technique for connected multi-vehicle systems has been proposed.
In \cite{trafficsign}, deep reinforcement learning (DRL)-based traffic light control has been proposed to minimize waiting times at intersections.
A common assumption of these studies is that the RSU receives the perfect sensing information from the vehicles. 
In practice, however, the transmission of high-resolution continuous sensing data is nearly impossible. 
For example, typical camera and LiDAR data rates are $100\sim700\, \text{Mbps}$ and $10\sim100\, \text{Mbps}$ per sensor, respectively\cite{7786130}.
Thus, in a scenario where sensing data from 50 vehicles are sent to the RSU, the required rate far exceeds the peak data rate of the 5G NR (i.e., $20\,\text{Gbps}$).

The main purpose of this paper is to propose a novel LMM-aided task control framework for V2X communications, called \textit{quantized feature-enhanced LMM for V2X communications (QF-LMMV2X)}.
A salient feature of QF-LMMV2X is to employ an LMM to interpret vehicular sensing data and then generate control commands for a wide range of vehicular tasks. 
To be specific, each VUE acquires sensing data, extracts task-relevant information, and then transmits it to the RSU. 
After receiving sensing and state information, the LMM deployed at the RSU generates control signals and commands and then transmits them back to the VUE.
The core ingredient of QF-LMMV2X is an LMM, a state-of-the-art generative model pre-trained on large-scale multimodal datasets, used to interpret a variety of input modalities, including RGB images, LiDAR point clouds, and radar signals.
Due to LMM's generalized capability in interpreting dynamic vehicular environment and diverse vehicular task instructions, QF-LMMV2X can handle various vehicular tasks, such as pedestrian detection, collision avoidance, traffic prediction, and direction control.
Note that conventional deep learning (DL) models such as U-Net \cite{ronneberger2015u,zou2019robust}, RetinaNet \cite{lin2017focal}, DQN \cite{8944051}, and SSD \cite{liu2016ssd} contain the trained knowledge for the task exclusively, so that they can perform only predefined tasks.


One challenge when using LMMs for V2X communication systems is the feedback overhead since VUEs need to transmit multimodal sensing information to the RSU.
To address this issue, we propose a vector quantized variational autoencoder (VQ-VAE)-based sensing feature quantization technique that maps high-dimensional sensing features to predefined codewords.
By mapping the high-dimensional continuous feature vector into the codeword in a compact codebook, the number of bits required for vehicle-to-infrastructure (V2I) transmission can be significantly reduced while task-relevant visual features, such as vehicle types and shapes, pedestrian silhouettes, traffic signs, and road boundaries, can be preserved.
Further, to improve feature extraction quality and compression efficiency, we divide the sensing information into foreground and background regions and then compress them in a different time interval.
Foreground data, crucial for the decision-making, is transmitted frequently, while less important background data is sent occasionally. 
This selective transmission strategy significantly improves compression efficiency without sacrificing the quality of task-relevant information.

The main contributions of this paper can be summarized as follows:
\begin{itemize}
    \item We propose an LMM-based V2X communication framework, dubbed QF-LMMV2X, that leverages state-of-the-art LMM to make efficient and holistic decisions for vehicular tasks.
    QF-LMMV2X consists of two main components, viz., the \textit{feature extractor} in the VUE and the \textit{command generator} in the RSU. 
    The feature extractor at the VUE extracts the visual feature representations from multimodal sensing data and quantizes them into compact representations for efficient uplink transmission to the RSU.
    Using the received features, the LMM-based command generator in the RSU generates action or control for vehicular tasks.

    \item We design a VQ-VAE-based feature quantization technique to map the sensing feature vector to the predefined codewords.
    Since the feature vector is inherently high-dimensional (e.g., 1024$\sim$2048 dimensions) and also each element is a real value, compression of the feature vector is indispensable.
    In contrast to conventional rule-based quantization that performs a fixed mapping of input features to discrete codewords, VQ-VAE jointly optimizes the encoder, decoder, and codebook by learning the distribution of the sensing data in an end-to-end manner.
    By directly learning from real-world vehicular environments, VQ-VAE can handle diverse and unpredictable scenarios.
    
    \item We propose a feedback overhead reduction technique, called foreground-background separation (FBS), which divides vision sensing information into foreground and background regions and transmits them with different time intervals.
    The essence of our approach is to transmit decision-making relevant foreground objects (e.g., vehicles and pedestrians) more often than the background elements (e.g., trees and buildings).
    In doing so, we can reduce the feedback overhead by more than 60\%.

    \item From the numerical results, we show that QF-LMMV2X achieves a significant improvement in car accident prediction precision (more than 25\%) compared to conventional collision avoidance systems.
    Furthermore, QF-LMMV2X achieves $0.78\,\text{dB}$ improvement in normalized mean square error (NMSE) over the vector quantization (VQ) technique under the same feedback constraint. 
    As a result, a traffic light control scheme based on QF-LMMV2X can achieve up to 54\% improvement in average vehicle speed compared to the conventional traffic control schemes.
\end{itemize}

Notations: Upper and lower case symbols are used to denote matrices and vectors, respectively.
$\|\mathbf{x}\|_{2}$ and $\|\mathbf{x}\|_{0}$ denote the Euclidean norm and $l_{0}$-norm, respectively.
$(\cdot)^{\text{H}}$ denotes the conjugate transpose.
$\mathbb{C}$ and $\mathbb{R}$ represent the sets of complex and real numbers, respectively.

\if\mycmd2 
\begin{figure*}[t]
    \centering
    \includegraphics[width=0.95\linewidth]{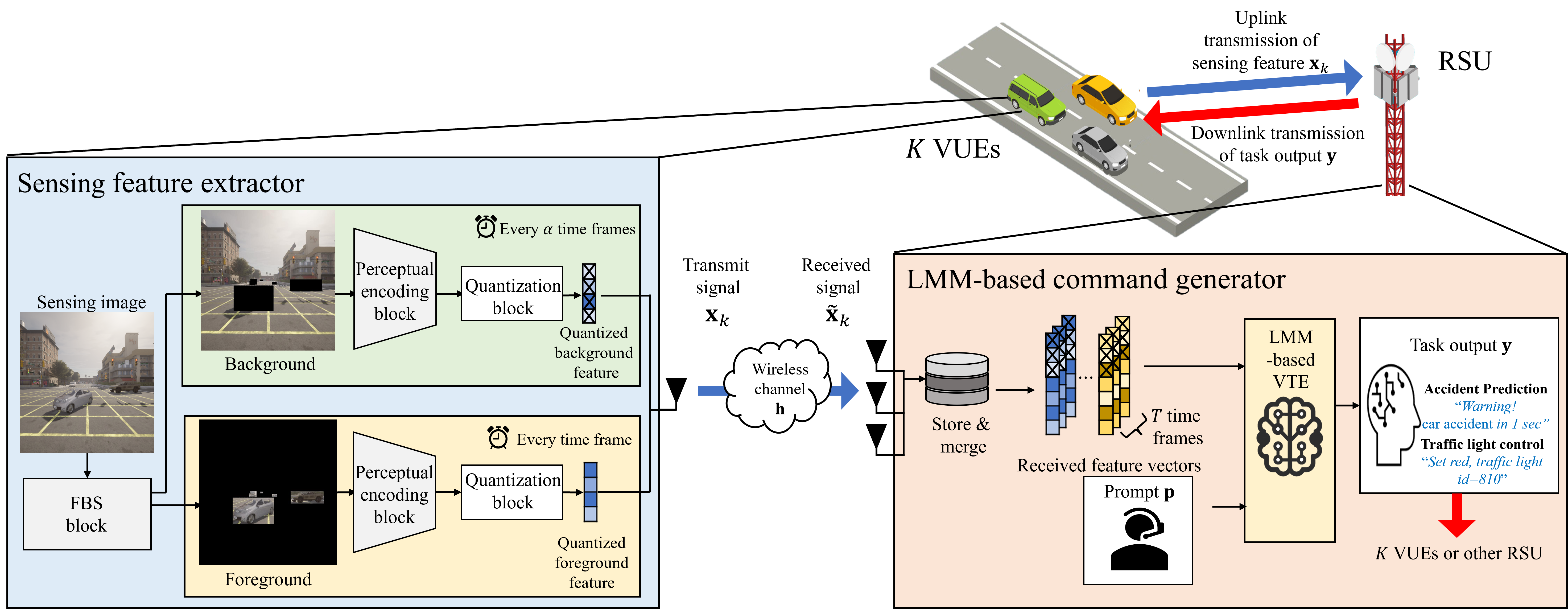}
    \caption{Overall structure of the proposed QF-LMMV2X.}
    \label{fig:arch}
    \vspace{1em}
\end{figure*}
\fi

\section{System Model of QF-LMMV2X Communications}



\subsection{Uplink V2X OFDM System Model}
We consider the orthogonal frequency division multiplexing (OFDM)-based uplink multiple-input multiple-output (MIMO) V2X communication system, where $K$ VUEs transmit signals to the RSU \cite{chaudhary2025channel,chaudhary2025unleashing}.
We assume that each VUE is equipped with $N_{V}$ antennas and the RSU employs a uniform planar array (UPA) with $N_{R} = N_x \times N_y$ antennas.
The $k$-th VUE equipped with an RGB camera sensor captures the sensing data $\mathbf{S}_k \in \mathbb{R}^{H\times W\times3}$ ($H$ and $W$ represent the height and width of the image, respectively, and the third dimension corresponds to the three RGB color channels).
From the sensing data $\mathbf{S}_k$, the quantized sensing feature vector $\mathbf{\bar{z}}_{k} \in \mathbb{R}^{d \times 1}$ is generated as
\begin{equation}
\mathbf{\bar{z}}_{k} = f_{\text{fe}}(\mathbf{S}_{k}; \boldsymbol{\Theta}), \label{2.1.1}
\end{equation}
where $d$ is the size of the quantized sensing feature vector, $f_{\text{fe}}(\cdot)$ is the feature extractor, and $\boldsymbol{\Theta}$ is the parameter set of the feature extractor.
The parameter set $\Theta$ denotes the collection of trainable weights and biases across all layers of the network, including convolutional filters and nonlinear activation functions.
The quantized sensing feature vector $\mathbf{\bar{z}}_{k}$ contains high-level semantic features extracted from the camera image.
For example, it includes task-relevant visual information such as vehicle types and positions, pedestrian silhouettes, road boundaries, and traffic signs.
Note that the feature extractor in our work is not limited to feature extraction, but also includes quantization, thereby producing a compact representation suitable for wireless transmission.
Considering the cost, mobility, and power limitation, we consider the scenario where VUEs handle lightweight and low-power DL-operations such as feature extraction and semantic segmentation, and the RSU performs LMM-based processing for downstream decision making.

At time slot $t$, the $k$-th VUE generates the sensing feedback matrix $ \mathbf{X}_k^{t} $ from the sensing feature vector $\mathbf{\bar{z}}_k^{t}$.
The sensing feedback signal matrix  $\mathbf{X}_{k}^{t}= \left[ \mathbf{x}_{k}^{t}[1],\cdots, \mathbf{x}_{k}^{t}[N_{S}] \right] \in \mathbb{C}^{N_{V} \times N_{S}} $ is given by
\begin{equation}
\mathbf{X}_{k}^{t}  = M_{\boldsymbol{\beta}} (C_{\boldsymbol{\alpha}}(\mathbf{\bar{z}}_{k}^{t} )), \label{2.1.2}
\end{equation}
where $N_S$ denotes the number of subcarriers, $\mathcal{C}_{\alpha}(\cdot)$ represents the channel coding function, and $\mathcal{M}_{\beta}(\cdot)$ denotes the modulation function. 
Here, $\alpha$ includes coding-related parameters such as the channel coding scheme, coding rate, and codeword length, while $\beta$ includes modulation-related parameters such as the modulation order and symbol mapping rule. 
This abstraction enables different coding and modulation schemes, including turbo/LDPC codes and QPSK/QAM, to be incorporated into the same QF-LMMV2X framework.

The choice of $\alpha$ and $\beta$ determines the tradeoff between transmission efficiency and reliability. 
For a given received SNR $\gamma$, the effective bit error probability can be abstractly represented as $p_b = g(\gamma; \alpha, \beta)$. 
Stronger channel coding or lower-order modulation improves robustness under noisy V2X links, whereas higher-order modulation enhances spectral efficiency but becomes more sensitive to channel noise. 
Therefore, the coding and modulation choices can directly affect the reliability of decoded sensing features and downstream LMM-based task performance.


Under this setup, the sensing feedback signals are transmitted over the time slots from $1$ to $T_{\text{sensing}}$ within a frame of length $T_{\text{frame}}$.
In 5G NR systems, a frame typically has a duration of 10~ms and consists of multiple time slots depending on the subcarrier spacing.
For notational simplicity, the time slot index $t$ is omitted in the following equation.
The sensing signal $\tilde{\mathbf{x}}_{k} \in \mathbb{C}^{N_{V} \times 1}$ is received at the RSU from the $k$-th VUE as
\begin{equation}
\tilde{\mathbf{x}}_k[s] = \mathbf{W}_k^{\mathrm{H}}[s]\mathbf{H}_k[s]\mathbf{x}_k[s] + \mathbf{n}_k[s], \label{2.1.3}
\end{equation}
where $\mathbf{H}_{k}[s] \in \mathbb{C}^{N_{R} \times N_{V}}$, $\mathbf{W}_{k}[s] \in \mathbb{C}^{N_{R} \times N_{V}}$, and $\mathbf{n}_k[s] \sim \mathcal{CN}(\mathbf{0}, \sigma_n^2 \mathbf{I})$ are the uplink channel matrix between the RSU and the $k$-th VUE, the combining matrix based on the uplink channel state information (CSI), and the additive Gaussian noise with variance $\sigma_n^2$ at the $s$-th subcarrier, respectively.

Following the same transmission framework as the sensing information, the VUE also transmits conventional V2I data. Specifically, the V2I data $\mathbf{z}_{\text{data},k}^{t}$ (e.g., vehicle status information such as speed, position, and control messages) is encoded and modulated to form the transmit signal $\mathbf{X}_{\text{data},k}^{t} = M_{\boldsymbol{\beta}} \big(C_{\boldsymbol{\alpha}}(\bar{\mathbf{z}}_{\text{data},k}^{t})\big)$, which is sent to the RSU over time slots $T_{\text{sensing}}+1$ to $T_{\text{frame}}$.


The reconstructed sensing feature vector $\tilde{\mathbf{z}}_k^t$ is obtained by performing demodulation and channel decoding on the received signal $\tilde{\mathbf{x}}_{k}$:
\begin{equation}
    \tilde{\mathbf{z}}_{k} = DeC_{\boldsymbol{\alpha}}(DeM_{\boldsymbol{\beta}}(\tilde{\mathbf{x}}_{k})), \label{2.1.4}
\end{equation}
where $DeC_{\boldsymbol{\alpha}}(\cdot)$ and $DeM_{\boldsymbol{\beta}}(\cdot)$ are the channel decoding and demodulation functions, respectively\footnote{Note that $DeC_{\boldsymbol{\alpha}}(\cdot)$ and $DeM_{\boldsymbol{\beta}}(\cdot)$ do not constitute exact mathematical inverses, since practical demodulation and decoding are inherently affected by channel noise and decoding errors.}. 
In practical V2X links, demodulation and channel decoding may be affected by channel noise, residual bit errors, or packet losses. 
To reflect such non-ideal communication effects, the decoded feature can be expressed as
\begin{equation}
\tilde{\mathbf{z}}_k^t = \bar{\mathbf{z}}_k^t + \mathbf{e}_k^t,
\end{equation}
where $\bar{\mathbf{z}}_k^t$ is the quantized feature before transmission and $\mathbf{e}_k^t$ denotes the residual feature distortion caused by imperfect demodulation and channel decoding. 
As the channel quality degrades, the magnitude of $\mathbf{e}_k^t$ increases, and the reconstructed sensing feature becomes less reliable, which can affect the LMM-based task output in \eqref{2.1.5}.

To relate quantization resolution to task performance, let $\mathbf{z}_k^t$ denote the original latent sensing feature before quantization, and express $\bar{\mathbf{z}}_k^t=\mathbf{z}_k^t+\mathbf{q}_k^t$, where $\mathbf{q}_k^t$ denotes the quantization distortion. 
The signal-to-quantization noise ratio (SQNR) of the quantized latent feature is defined as
\begin{equation}
\mathrm{SQNR}_k =
\frac{\mathbb{E}\left[\|\mathbf{z}_k^t\|_2^2\right]}
{\mathbb{E}\left[\|\mathbf{q}_k^t\|_2^2\right]}.
\end{equation}
As the quantization resolution increases, $\mathbb{E}[\|\mathbf{q}_k^t\|_2^2]$ decreases, thereby improving the feature fidelity observed by the LMM.
Combining the quantization and communication distortions, the decoded feature can be expressed as
\begin{equation}
\tilde{\mathbf{z}}_k^t
=
\mathbf{z}_k^t+\mathbf{q}_k^t+\mathbf{e}_k^t.
\end{equation}
Therefore, an increased SQNR reduces the quantization-induced component of the LMM input distortion, thereby helping preserve task-relevant semantic information in the decoded feature $\tilde{\mathbf{z}}_k^t$.

Using the decoded features from all VUEs, the RSU generates the output of vehicular tasks $\mathbf{y}$ as
\begin{equation}
    \mathbf{y} = f_{\text{lmm-cg}}(\tilde{\mathbf{z}}_{1},\cdots,\tilde{\mathbf{z}}_{K}; \mathbf{q}, \boldsymbol{\phi}_{\text{lmm-cg}}), \label{2.1.5}
\end{equation}
where $f_{\text{lmm-cg}}(\cdot)$ is the LMM-based command generator, $\mathbf{q}$ is the task-specific prompt (i.e., the query input), and $\boldsymbol{\phi}_{\text{lmm-cg}}$ is the parameter set of the LMM-based command generator.
We note that the prompt $\mathbf{q}$ is a natural language query that is first tokenized and then mapped to numerical token embeddings before being processed by the LMM.
For example, in the traffic signal control task, the prompt $\mathbf{q}$ can be a natural language instruction such as ``\textit{Determine the optimal traffic signal configuration to maximize vehicle flow at a four-way intersection based on the current traffic conditions.}"

\subsection{Basics of Large Multimodal Models}
In our work, LMM is used as a unified decision-making engine that processes multimodal sensing input and generates context-aware outputs in real time.
Recent LMMs such as LLaVA \cite{zhou2024tinyllava}, BLIP-2 \cite{li2023blip}, and Kosmos-2 \cite{kosmos2} showcase the potential of this approach by combining vision and language understanding within a single model.
One of the main advantages of LMM is the prompt-based control, which guides the model to perform various tasks through carefully crafted input prompts (see examples in Section IV.C).
For example, by simply changing the prompt, the same network can shift from descriptive perception (e.g., scene understanding) to prescriptive reasoning (e.g., collision prediction or cooperative maneuver generation), thereby supporting various vehicular subtasks.
To better deal with domain-specific problems, we employ the low-rank adaptation (LoRA)-based fine-tuning technique \cite{hu2021lora}.
In the LoRA scheme, by updating the weights of the low-rank matrices instead of the entire network, training efficiency can be enhanced substantially while mitigating the data overfitting problem. 
We will discuss this technique in more detail in Section IV.

To formalize the generation process, we briefly discuss how an LMM produces output tokens in response to multimodal inputs and prompts.
Given quantized sensing features and a task-specific query, the model transforms them into a sequence of latent embeddings.
Each embedding represents the $n$-th token of the output.
Formally, the LMM generates a sequence of response tokens $\{\mathbf{y}[n]\}_{n=1}^{N_{\text{token}}}$ 
where each token  $\mathbf{y}[n]$ represents the latent embedding of the $n$-th output token. 
This process is modeled as a conditional distribution parameterized by $\boldsymbol{\phi}$:
\begin{align}
    P_{\boldsymbol{\phi}}( \mathbf{y} | \{\tilde{\mathbf{z}}_k\},\mathbf{q}) = 
    \prod_{n=1}^{N_{\text{token}}} P_{\boldsymbol{\phi}}(\mathbf{y}[n]|\{\tilde{\mathbf{z}}_k\}_{k=1}^{K}, \mathbf{q}, \{\mathbf{y}[m]\}_{m=1}^{n-1}),
\label{2.2.1}
\end{align}
where $\boldsymbol{\phi}$ is the set of training parameters of the LMM.
Here, $\{\mathbf{y}[m]\}_{m=1}^{n-1}$ denotes the sequence of previously generated tokens in the autoregressive decoding process, while $\{\tilde{\mathbf{z}}_k\}_{k=1}^{K}$ and $\mathbf{q}$ represent the external sensing inputs and the task prompt, respectively. 
Fine-tuning is formulated as a problem to maximize the likelihood of ground-truth sequences on a dataset $\mathcal{D}$:
\begin{align}
    \max_{\boldsymbol{\phi}} 
    \sum_{(\{\tilde{\mathbf{z}}_k\}_{k=1}^{K},\mathbf{q},\mathbf{y})\in \mathcal{D}}
    \prod_{n=1}^{N_{\text{token}}} 
    P_{\boldsymbol{\phi}}
    (\mathbf{y}[n]|\{\tilde{\mathbf{z}}_k\}_{k=1}^{K}, \mathbf{q}, \{\mathbf{y}[m]\}_{m=1}^{n-1}).
\label{modifiedloss}
\end{align}

\subsection{Conventional Quantization Techniques}
As mentioned, it is not so practical to transmit high-dimensional sensing information to the RSU under strict bandwidth and latency constraints.  
To mitigate the communication overhead, a quantization technique that compresses full-precision feature vectors into compact discrete representations is needed.
In this subsection, we briefly explain two well-known quantization techniques: \textit{uniform quantization} and \textit{vector quantization}.
\begin{itemize}
    \item \textit{Uniform quantization} is a simple quantization technique that converts full-precision values to discrete values by evenly spacing the quantization levels \cite{widrow1956study}.
    Specifically, the input data range is divided into equal intervals $L$, and each input value is assigned to the nearest quantization level.
    Then, the $i$-th element of the feature vector $\mathbf{z}_{k}$ is represented by its nearest quantized level $\bar{z}_{k,i}$:
    \if\mycmd1
    \begin{align}
    \bar{z}_{k,i} = Q(z_{k,i}) = \text{round}\left(\frac{z_{k,i} - z_{\text{min}}}{\Delta}\right) \cdot \Delta + z_{\text{min}}, \quad i = {1, \dots, d} , 
    \end{align}
    \fi
    \if\mycmd2
    \begin{align}
    &\bar{z}_{k,i} = Q(z_{k,i}) \nonumber \\ &= \text{round}\left(\frac{z_{k,i} - z_{\text{min}}}{\Delta}\right) \cdot \Delta + z_{\text{min}}, \, i = {1, \dots, d}, 
    \end{align}
    \fi
    where $ \Delta = \frac{z_{\text{max}} - z_{\text{min}}}{L} $ is the size of the quantization step, and $ \text{round}(\cdot) $ denotes the rounding operation to the nearest quantization level.

    \item \textit{Vector quantization} is a lossy compression technique that maps a high-dimensional vector to the closest codeword in a predefined codebook.
    The VQ codebook $\mathcal{C}_{\text{VQ}}=\{ \mathbf{c}_{1}, \cdots ,\mathbf{c}_{2^{B}} \}$ is typically generated using the $K$-means clustering algorithm that partitions the feature space into $2^{B}$ non-overlapping regions based on Euclidean distance~\cite{hamerly2003learning, lee1997modified,byungju2015}.
    To map each block of the feature into a single codeword, we first divide the sensing feature vector $\mathbf{z}_k$ into $M$ subvectors $\mathbf{z}_{k,m} \in \mathbb{R}^{d/M}$ using a projection matrix $\mathbf{P}_m$:
    \begin{align}
        \mathbf{z}_{k,m} = \mathbf{P}_m \mathbf{z}_k.
    \end{align}
    By mapping each subvector $\mathbf{z}_{k,m}$ to the centroid of its closest partition region (i.e., the closest codeword $\mathbf{c}_{i^*}$), we obtain the quantized vector $\bar{\mathbf{z}}_{k,m}$:
    \begin{align}
        \bar{\mathbf{z}}_{k,m}  =\mathbf{c}_{i^*}, \quad i^*=\arg\min_{i \in \{ 1, \cdots, 2^{B} \} } \|\mathbf{z}_{k,m} - \mathbf{c}_{i}\|^2,
        \label{2.3.3}
    \end{align}
    where $i^*$ is the index of the selected codeword $\mathbf{c}_{i^*} \in \mathcal{C}_{\text{VQ}}$.
    Through this process, the full-precision feature vector is compactly expressed as discrete indices while retaining the essential structure of the original feature.

\end{itemize}

\if\mycmd1 
\begin{figure*}[t]
    \centering
    \includegraphics[width=0.98\linewidth]{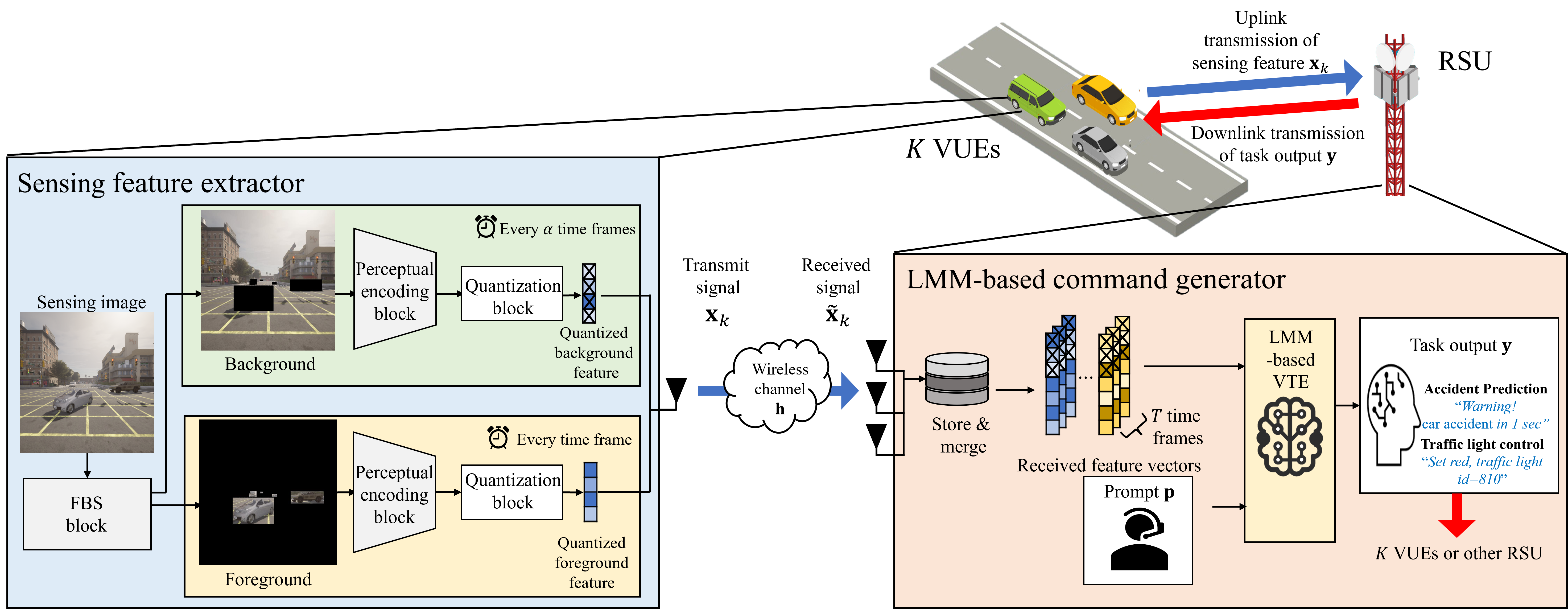}
    \caption{Overall structure of the proposed QF-LMMV2X.}
    \label{fig:arch}
\end{figure*}
\fi

\if\mycmd2
\begin{figure*}[t]
    \centering
    \includegraphics[width=0.95\linewidth]{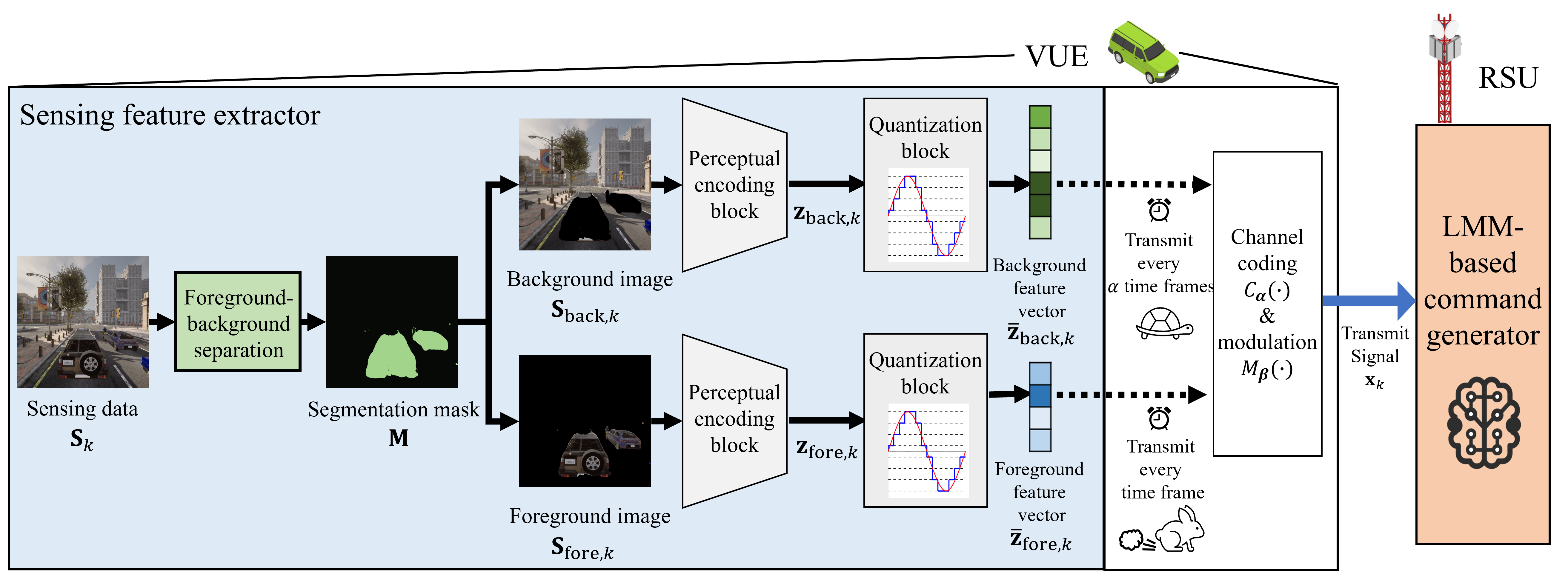}
    \caption{The structure of sensing feature extractor at VUE.}
    \label{fig:sensingencoder}
\end{figure*} 
\fi

\if\mycmd1 
\section{Quantized Feature-enhanced Large Multimodal Model\\ for V2X Communications}
\fi
\if\mycmd2
\section{Quantized Feature-enhanced Large Multimodal Model for V2X Communications}
\fi
Main goal of QF-LMMV2X is to interpret multimodal sensing information from the vehicular environment and then generate appropriate control commands (e.g., braking, lane changes, intersection timing) for autonomous vehicles using an LMM.
To mitigate the computational burden of processing high-dimensional sensing data in resource-constrained VUEs, QF-LMMV2X offloads the decision-making task to the LMM deployed at the RSU.
Specifically, each VUE extracts a compact feature vector representing surrounding traffic conditions from the sensing observations and then quantizes and transmits it to the RSU.
After integrating the received features, the LMM in the RSU generates traffic-aware control commands to optimize overall flow and safety.
The two key ingredients for this task are 1) the sensing feature extractor and 2) the LMM-based command generator (see Fig. \ref{fig:arch}).

\subsection{Sensing Feature Extractor at VUE}
As shown in Fig.~\ref{fig:sensingencoder}, the sensing feature extractor consists of three blocks: FBS, perceptual encoding block, and quantization blocks.
In the FBS block, the sensing data $\mathbf{S}_{k}$ of the $k$-th VUE is separated into the task-relevant foreground region $\mathbf{S}_{\text{fore},k}$ and the background region $\mathbf{S}_{\text{back},k}$. 
Note that objects in the foreground (e.g., vehicles, pedestrians, and trucks) contain crucial information for vehicular tasks, while background elements (e.g., trees, poles, and buildings) provide less important and typically static information for the vehicular decision-making process.
By sending the foreground information more often than the background information, we can improve the feedback efficiency.
As shown in Fig. 2, the FBS block generates a foreground segmentation mask $\mathbf{M} \in \mathbb{R}^{H\times W}$, assigning 1 to the foreground pixels and 0 to the background pixels, to provide precise separation at the pixel-level.
The segmentation mask $\mathbf{M}$ is produced using YOLOv8, a lightweight CNN-based segmentation network \cite{10533619,ahn2024sensing}\footnote{YOLOv8s comprises approximately 11.2 million parameters and 28.6 GFLOPs at an input resolution of $640 \times 640$, making it significantly smaller than larger variants of YOLOv8 while maintaining competitive accuracy.}. 
The segmentation network performs multi-level feature extraction: shallow layers preserve fine details such as edges and textures, while deeper layers capture semantic context such as object categories and shapes.
At the output layer of the segmentation network, a sigmoid function produces pixel-wise probabilities which are thresholded to yield binary foreground and background labels.
Specifically, the $(h, w)$-th pixel of the segmentation mask $\mathbf{M}$ is defined as
\begin{align}
    M_{h,w} & = o_{h,w}, \quad h \in \{1,\dots,H\},  w \in \{1,\dots,W\},
\end{align}
where $o_{h,w} \in \{0, 1\}$ is the class label. Using this, the sensing data $\mathbf{S}_{k}$ is separated into the foreground sensing data $\mathbf{S}_{\text{fore},k}$ and the background sensing data $\mathbf{S}_{\text{back},k}$:
\if\mycmd1
\begin{align}
    \mathbf{S}_{\text{fore},k} = \mathbf{S}_k \cdot \left( \mathbf{M} \otimes \mathbf{1}_\text{rgb} \right), \quad \mathbf{S}_{\text{back},k} = \mathbf{S}_k \cdot \left( \mathbf{M}^{c} \otimes \mathbf{1}_\text{rgb} \right),
\end{align}
\fi
\if\mycmd2
\begin{align}
    \mathbf{S}_{\text{fore},k} = \mathbf{S}_k \cdot \left( \mathbf{M} \otimes \mathbf{1}_\text{rgb} \right), \,\mathbf{S}_{\text{back},k} = \mathbf{S}_k \cdot \left( \mathbf{M}^{c} \otimes \mathbf{1}_\text{rgb} \right),
\end{align}
\fi
where $\mathbf{1}_\text{rgb} \in \mathbb{R}^{1 \times 1 \times 3}$ is an all-ones tensor used to broadcast the mask across the RGB channels and $\mathbf{M}^{c}$ is the complement of the binary mask $\mathbf{M}$, i.e., $\mathbf{M}^{c} = \mathbf{1} - \mathbf{M}$.

\if\mycmd1
\begin{figure*}[t]
    \centering
    \includegraphics[width=1\linewidth]{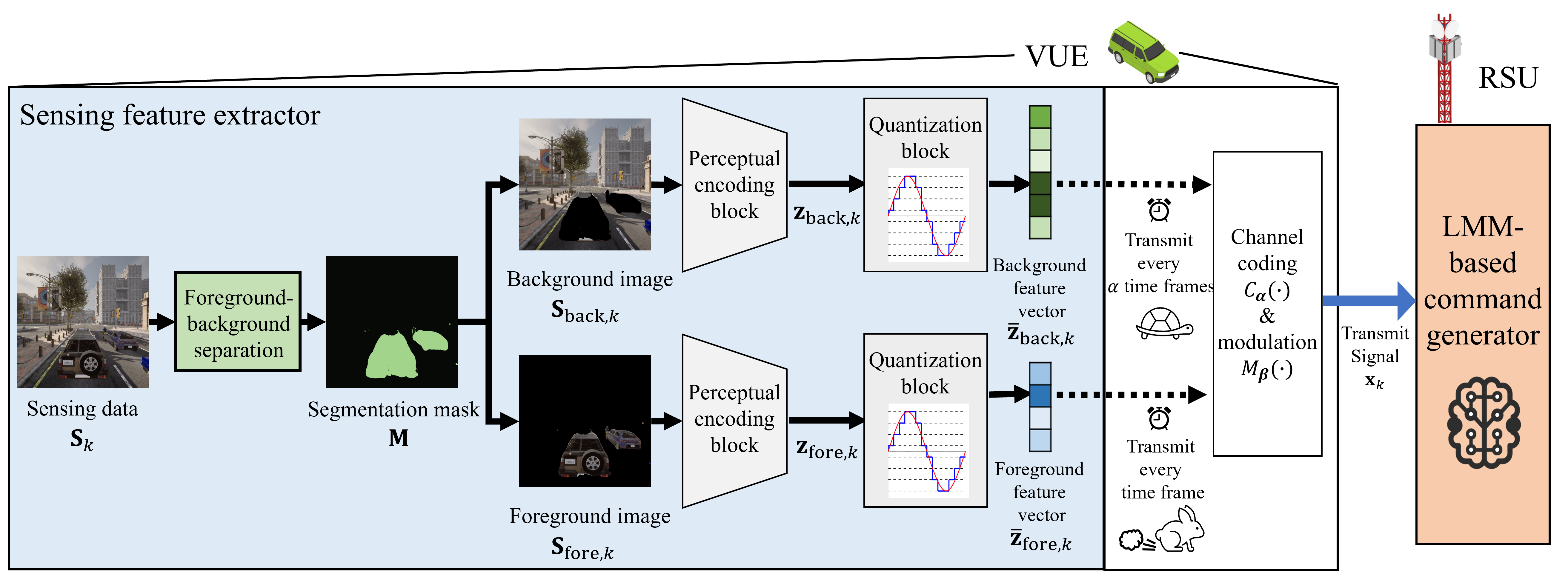}
    \caption{The structure of sensing feature extractor at VUE.}
    \label{fig:sensingencoder}
\end{figure*} 
\fi
In the perceptual encoding block, we extract the task-relevant visual features from the sensing data using a pre-trained vision model.
To capture high-level semantic representations instead of low-level spatial features provided by the YOLOv8s-based FBS block, we employ the SigLIP network~\cite{zhai2023sigmoid}.
The SigLIP encoder produces general-purpose embeddings that capture semantic patterns such as object categories, textures, and spatial relations. 
When combined with FBS separation, these embeddings become more task-oriented since foreground features emphasize traffic participants and critical road objects, while background features capture contextual information such as lane structure and the surrounding environment.
This complementary representation ensures that the extracted features are relevant to V2X communication and control tasks.
Each VUE extracts the feature vectors $\mathbf{z}_{\text{back},k}, \mathbf{z}_{\text{fore},k} \in \mathbb{R}^{d \times 1}$ from the corresponding sensing data $\mathbf{S}_{k}$:
\if\mycmd1
\begin{align}
    \mathbf{z}_{\text{back},k} &= f_{\text{per}}(\mathbf{S}_{\text{back},k}; \boldsymbol{\theta_{\text{per}}}), \quad \mathbf{z}_{\text{fore},k} = f_{\text{per}}(\mathbf{S}_{\text{fore},k}; \boldsymbol{\theta_{\text{per}}}),
\label{3.1.1}
\end{align}
\fi
\if\mycmd2
\begin{align}
    \mathbf{z}_{\text{back},k} &= f_{\text{per}}(\mathbf{S}_{\text{back},k}; \boldsymbol{\theta_{\text{per}}}), \, \mathbf{z}_{\text{fore},k} = f_{\text{per}}(\mathbf{S}_{\text{fore},k}; \boldsymbol{\theta_{\text{per}}}),
\label{3.1.1}
\end{align}
\fi
where $f_{\text{per}}$ is the perceptual encoding function, $d$ is the dimension of the sensing feature vector, and $\boldsymbol{\theta_{\text{per}}}$ is the parameter set of the perceptual encoding block.

Finally, in the quantization block, we use the VQ-VAE, a deep learning-based quantization technique that optimizes the design of a discrete codebook $\mathcal{C}$ using a dataset consisting of large-scale feature vectors \cite{van2017neural}.
Unlike the conventional VQ technique whose codebook is fixed and precomputed, VQ-VAE jointly optimizes the encoder, decoder, and codebook in an end-to-end manner to adapt to variations in the distribution of input features.
This adaptability is particularly important, since environmental conditions, object dynamics, and sensor noise can vary significantly over time and location in V2X scenarios.
VQ-VAE demonstrates strong generalization capability in inference, maintaining robust quantization performance even under unseen feature distributions \cite{futami2025information}. 
This generalization stems from the fact that joint optimization drives the codebook vectors to approximate the underlying latent manifold of the feature space, rather than memorizing individual samples.
Collectively, these properties make VQ-VAE especially suitable for vehicular applications, where the underlying environment changes dynamically.

From a systematic perspective, the quantization block in the VUE is associated with the encoder of the VQ-VAE, and the dequantization block in the RSU serves as the decoder.
The encoder quantizes the full-precision feature vector to the nearest codewords in $\mathcal{C}$, and the decoder reconstructs continuous representations from the quantized outputs.
After dividing the sensing feature vector $\mathbf{z}_k$ into $M$ subvectors $\mathbf{z}_{k,1},\cdots \mathbf{z}_{k,M}$ (see \eqref{2.3.3}), each subvector $\mathbf{z}_{k,m}$ is quantized as
\begin{equation}
        \bar{\mathbf{z}}_{k,m} = \mathbf{c}_{j^{*}}= f_{\text{qnt}}(\mathbf{z}_{k,m}; \boldsymbol{\theta}_{\text{qnt}}),  j^*=\argmin_{j \in \{ 1, \cdots, 2^{B} \} } \|\mathbf{z}_{k,m} - \mathbf{c}_{j}\|^2,
\end{equation}where $B$ is the number of quantization bits, $\mathbf{c}_{j} \in \mathbb{R}^{ d/M }$ is a codeword vector, and $d$ is the dimension of the full feature vector.
The codebook $\mathcal{C}=f_{\text{cb}}(\boldsymbol{\theta}_{\text{qnt}})$ depends on the parameter set $\boldsymbol{\theta}_{\text{qnt}}$ of the quantization block and is adaptively updated to match the distribution of input features.
The quantization error is closely related to the vehicular task performance since the LMM-based command generator operates on reconstructed sensing features. 
A smaller quantization error better preserves task-relevant semantic information, such as vehicle positions, object shapes, and road boundaries, thereby improving the reliability of LMM-based decisions. 
This relationship is empirically verified in Section V.B, where improved reconstruction quality leads to higher accident prediction precision.

To construct $f_{\text{qnt}}$ in a task-aware manner, $\boldsymbol{\theta}_{\text{qnt}}$ is optimized by minimizing a normalized reconstruction loss:
\begin{align}
\min_{\theta_{\text{qnt}}}
\frac{1}{K}\sum_{k=1}^{K}\sum_{m=1}^{M}
\frac{\|\bar{\mathbf{z}}_{k,m}-\mathbf{z}_{k,m}\|_2^2}
{\|\mathbf{z}_{k,m}\|_2^2+\epsilon_{\text{n}}}.
\end{align}
To improve numerical stability, the denominator in (18) is implemented with a small positive constant $\epsilon_{\mathrm{n}}$.
Thus, the denominator is explicitly lower-bounded as $\|\mathbf{z}_{k,m}\|_2^2+\epsilon_{\mathrm{n}} \geq \epsilon_{\mathrm{n}}$,
regardless of the feature norm.
This prevents division by near-zero values and mitigates unstable gradients when the feature norm becomes very small.
We also note that the encoder output is normalized before the quantization to keep the feature scale within a controlled range during training.
Therefore, the $\epsilon_{\mathrm{n}}$-regularized denominator and encoder-output normalization serve as practical safeguards for stable training.
This loss induces $f_{\text{qnt}}$ to reduce NMSE while aligning quantization with downstream objectives. 
The quantized feature vector $\bar{\mathbf{z}}_{k}=[\bar{\mathbf{z}}_{k,1}^{\text{T}},\ldots,\bar{\mathbf{z}}_{k,M}^{\text{T}}]^{\text{T}}$ is modulated and encoded into the transmit signal $\mathbf{x}_{k}$ and then sent to the RSU via the V2I link (see \eqref{2.1.2} and \eqref{2.1.3}).

\if\mycmd1
\begin{figure*}[t]
    \centering
    \includegraphics[width=1\linewidth]{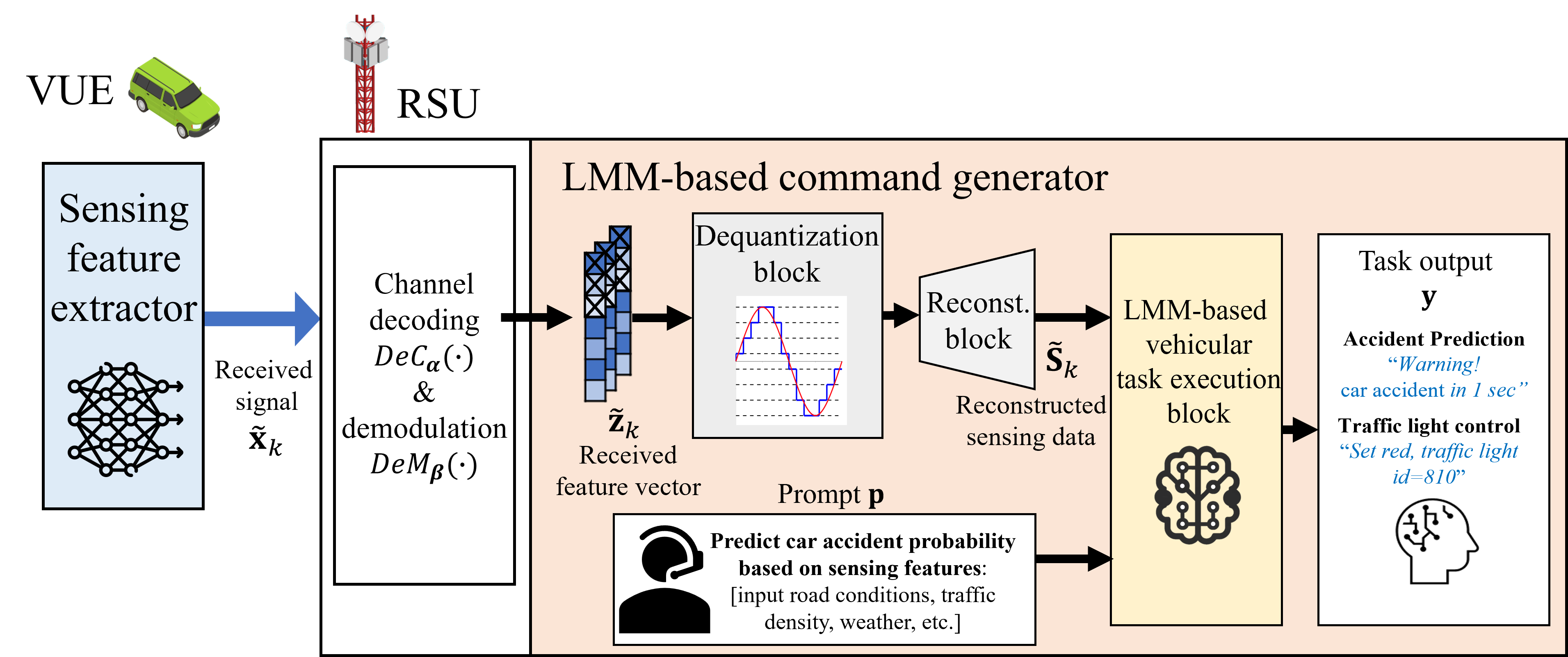}
    \caption{The structure of the LMM-based command generator at RSU.}
    \label{fig:LMMDecoder}
\end{figure*} 
\fi
\if\mycmd2
\begin{figure*}[t]
    \centering
    \includegraphics[width=0.8\linewidth]{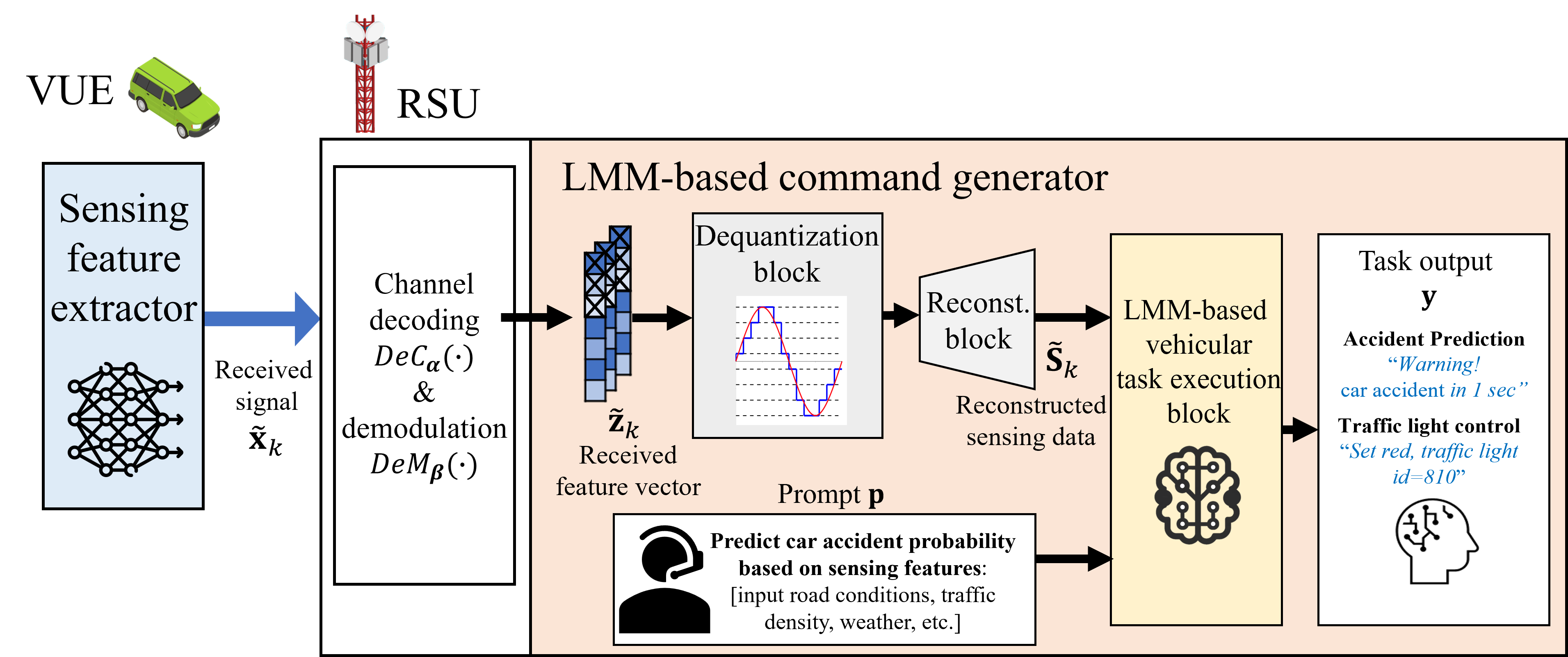}
    \caption{The structure of the LMM-based command generator at RSU.}
    \label{fig:LMMDecoder}
\end{figure*} 
\fi

\subsection{LMM-based Command Generator at RSU}
The LMM-based command generator infers the task output $\mathbf{y}$ from the received feature vectors $\tilde{\mathbf{z}}_{k}$ and the task prompt $\mathbf{q}$ (see Fig. \ref{fig:LMMDecoder}). 
By leveraging the strong reasoning and contextual understanding capabilities of LMMs, we can generate the output of a given task.
For example, given foreground and background features that describe the traffic scene and a prompt such as ``\textit{What is the optimal traffic signal at the intersection?}”, the LMM-based command generator outputs a command such as ``\textit{set the traffic light in the north direction to green.}"
The LMM-based command generator consists of three components: a dequantization block, a reconstruction block, and an LMM-based vehicular task execution (VTE) block. The three blocks operate sequentially to transform quantized features into task-specific decisions.

The overall process is as follows.
The RSU decodes the received sensing signal $\tilde{\mathbf{x}}_{k}$ into $\tilde{\mathbf{z}}_{k}$, as shown in (\ref{2.1.4}).
When the background feature vector $\tilde{\mathbf{z}}_{\text{back},k}$ is received in time frame $t$, the RSU stores it in memory and reuses it until a new background feature vector is received.
As mentioned, since the background feature vector is updated periodically, the LMM-based command generator combines the foreground and the most recent background features.
Specifically, the LMM-based command generator concatenates the background feature vector $\tilde{\mathbf{z}}_{\text{back},k}$ received in the time frame $t-\Delta t$ with the foreground feature vector $\tilde{\mathbf{z}}_{\text{fore},k}$ received in the time frame $t$:
\begin{align}
    \tilde{\mathbf{z}}_{k}^{t} = \left[ \tilde{\mathbf{z}}_{\text{back},k}^{t-\Delta t }; \, \tilde{\mathbf{z}}_{\text{fore},k}^{t}\right],
\end{align}
where $\Delta t < T_{\text{back}}$ is the interval between the most recent reception time of the background feature vector and the current time frame $t$.

The reconstructed sensing feature $\tilde{\mathbf{z}}_{k}^{t}$ is then passed through the VQ-VAE decoder $f_{\text{deqnt}}$ and the reconstruction network $f_{\text{rec}}$ to generate the reconstructed sensing data $\tilde{\mathbf{S}}_{k}^{t}$:
\begin{align}
\tilde{\mathbf{S}}_{k}^{t}
= f_{\text{rec}} (f_{\text{deqnt}}\left(\tilde{\mathbf{z}}_{k}^{t}; \boldsymbol{\theta}_{\text{qnt}}\right), \boldsymbol{\theta}_{\text{rec}}),
\end{align}
where $\boldsymbol{\theta}_{\text{qnt}}$ is the parameter set of the VQ-VAE.
This reconstructed sensing data $\tilde{\mathbf{S}}_{k}^{t}$ and the prompt $\mathbf{q}$ are used as input to the LMM-based VTE block. 
To capture rich contextual information about the surrounding environment, we set the prompt $\mathbf{q}$ according to the vehicular task, e.g., “\textit{What is the optimal traffic signal at the crossroad?}”
The RSU generates the task output $\mathbf{y}$ using the LMM-based VTE block $f_{\text{lmm}}$:
\begin{align}
    \mathbf{y}^{t} = f_{\text{lmm}}(\{\{\tilde{\mathbf{S}}_k^{\tau}\}_{k=1}^{K}\}_{\tau=t-T-L+1}^{t-L}, \mathbf{q}; \boldsymbol{\phi}_{\text{lmm}}),
\label{3.1.4}
\end{align}
where $\boldsymbol{\phi}_{\text{lmm}}$ is the set of model parameters, $L$ is the time-to-collision (TTC), and $T$ is the length of the observation time window (i.e., the number of consecutive past time frames considered by the model for prediction).
Specifically, as illustrated in Fig.~4, the LMM exploits sensing features collected over the time indices $\tau = t-T-L+1$ to $\tau = t-L$, which form an observation window of length $T$. 
The TTC $L$ determines how far the observation window is shifted from the prediction time $t$, while $T$ specifies the number of past sensing frames included in the model input.
In our study, we use TinyLLaVA-3.1B as the backbone of LMM due to its favorable trade-off between computational efficiency and multimodal reasoning capability \cite{zhou2024tinyllava}. 
As mentioned, to adapt the pre-trained model to V2X-specific tasks, we perform the fine-tuning using LoRA, which updates only a small subset of trainable weights while preserving the weights of backbone (see Section IV for details).

\if\mycmd2
\begin{figure}[t] 
\centering 
    \includegraphics[width=1\linewidth]{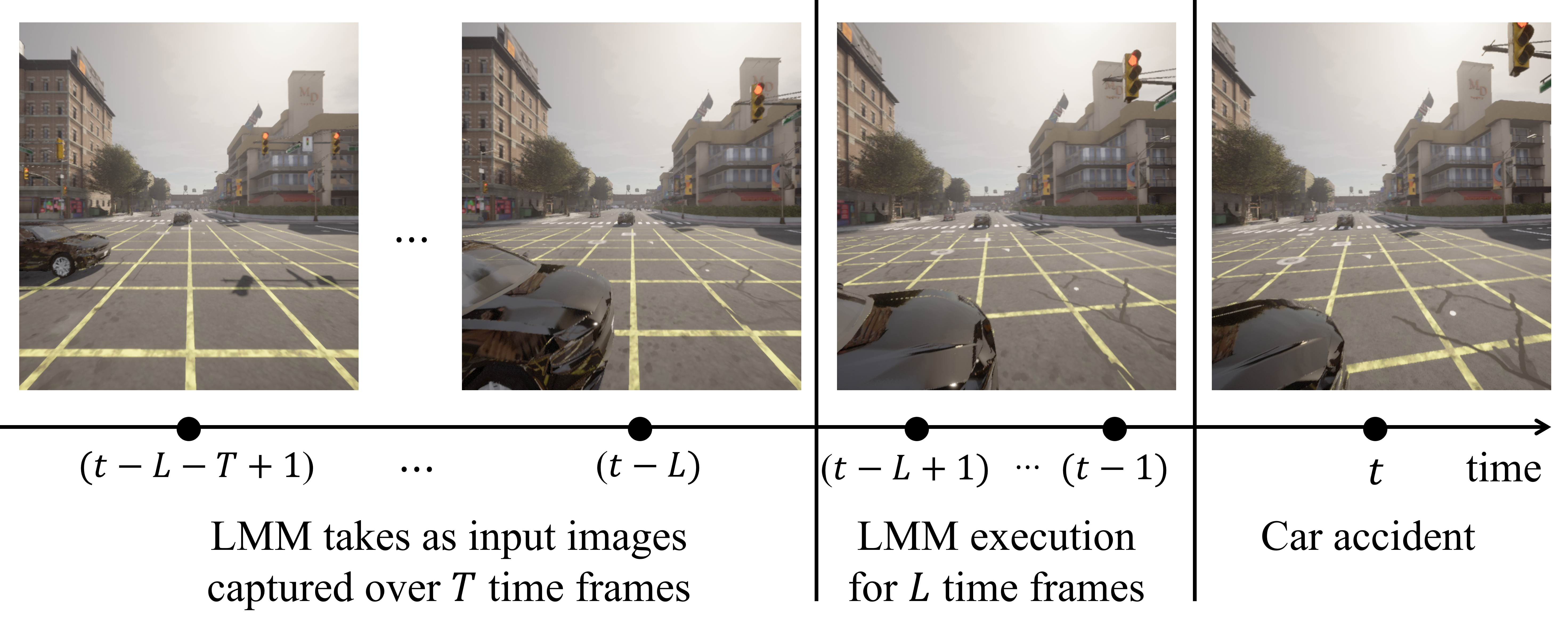}
    \caption{Visualization of car accident prediction.}
    \label{fig:caraccident}
\end{figure}
\fi

\subsection{Overall Procedure of QF-LMMV2X}
\if\mycmd1
\begin{figure}[t]
    \centering
    \includegraphics[width=0.7\linewidth]{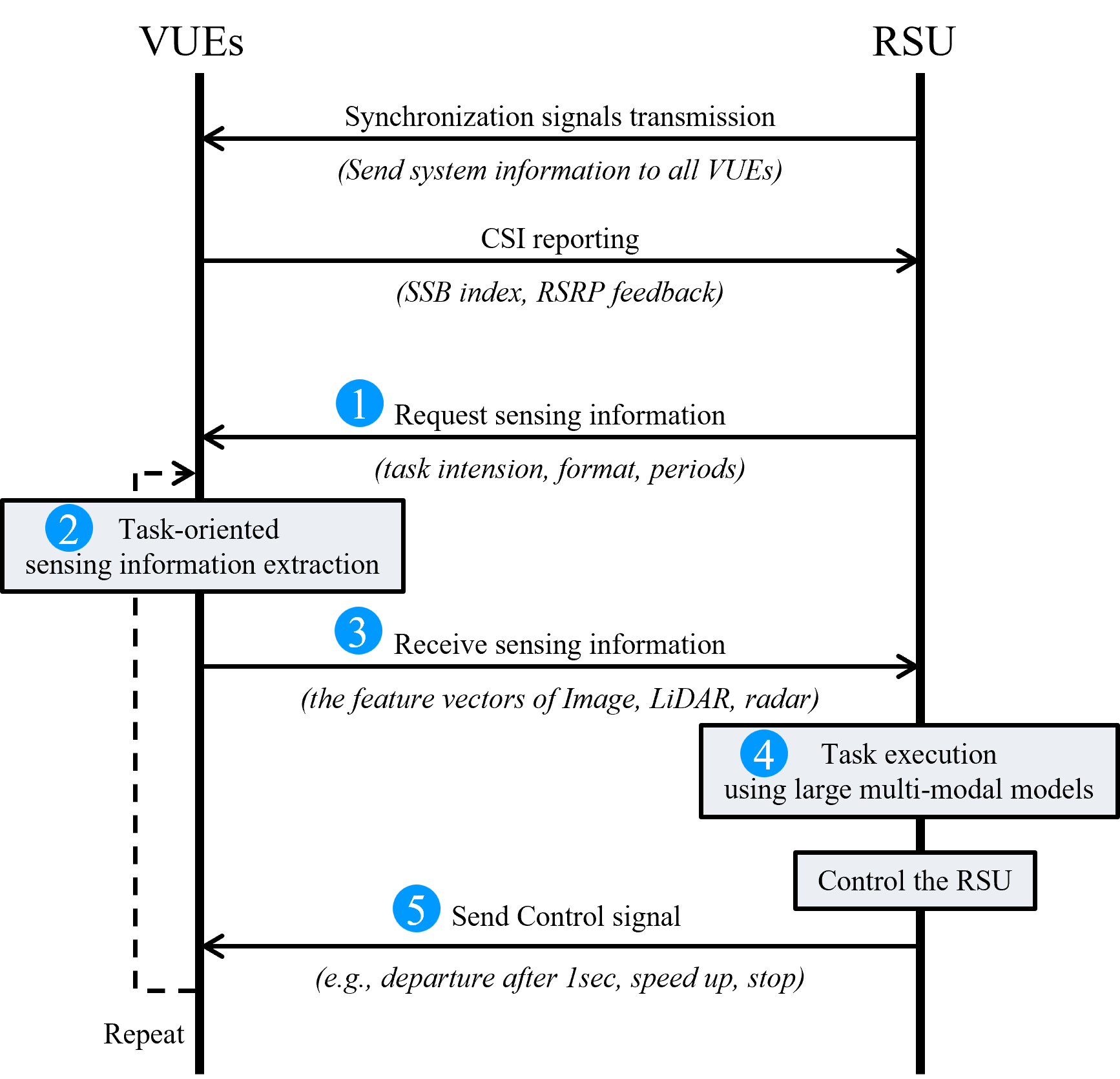}
    \caption{Overall procedure of QF-LMMV2X.}
    \label{fig:procedure}
\end{figure}
\fi
\if\mycmd2
\begin{figure}[t]
    \centering
    \includegraphics[width=1\linewidth]{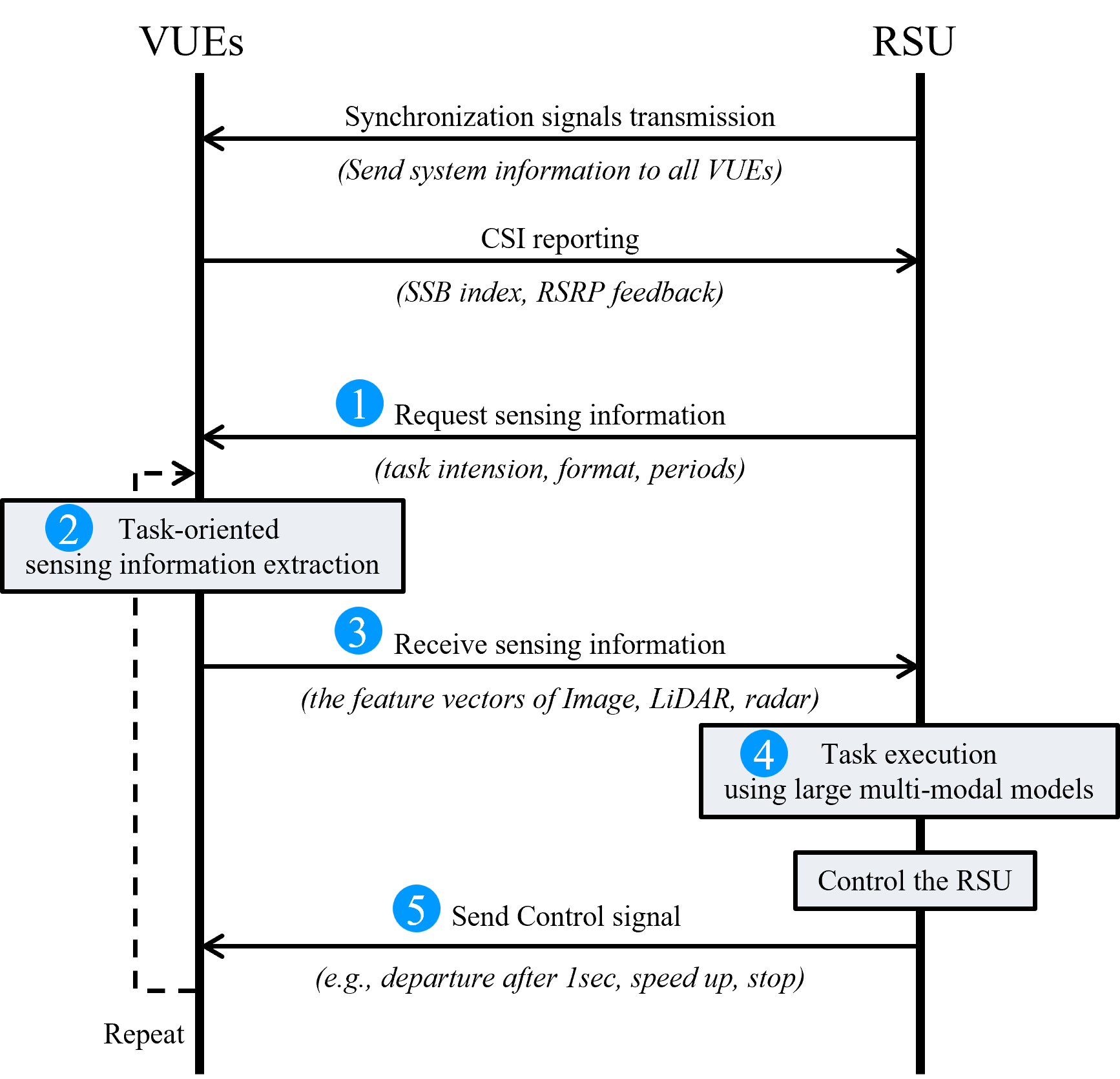}
    \caption{Overall procedure of QF-LMMV2X.}
    \label{fig:procedure}
\end{figure}
\fi
\if\mycmd2
\begin{figure*}[t]
    \centering
    \includegraphics[width=0.95\linewidth]{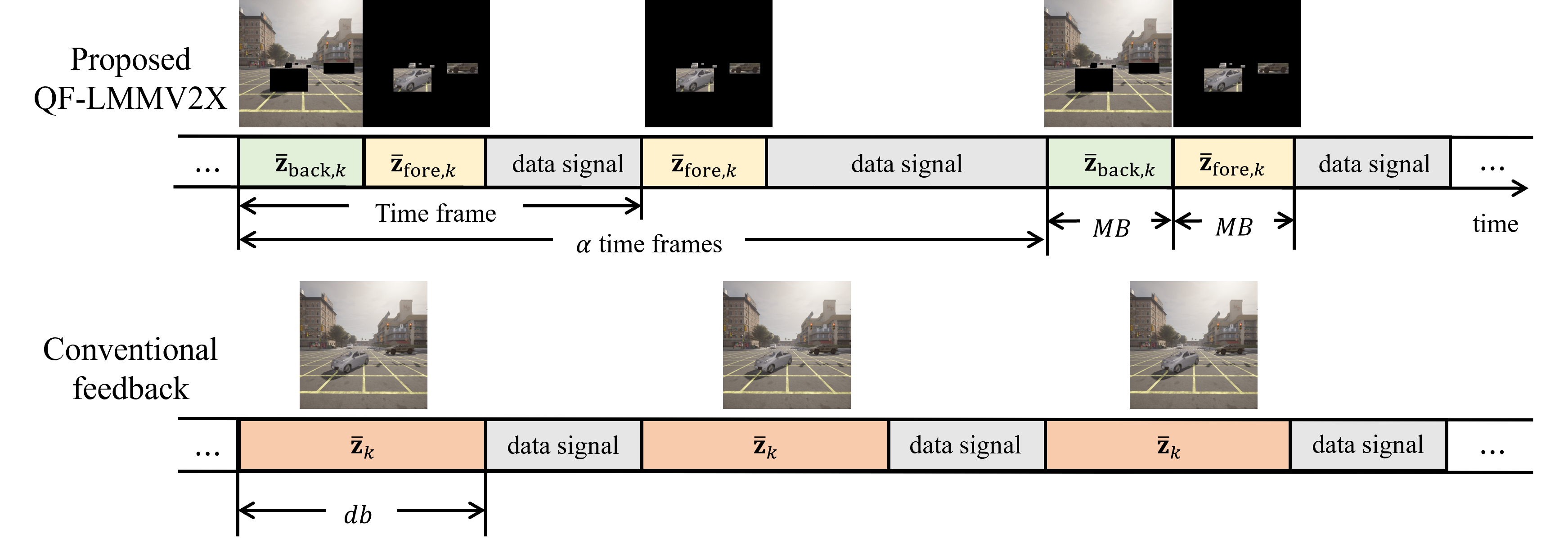}
    \caption{The timeline of sensing feature feedback.}
    \label{fig:timeline}
\end{figure*} 
\fi
As depicted in Fig. \ref{fig:procedure}, the operational flow of QF-LMMV2X consists of five steps.
\begin{enumerate}
    \item \textbf{Sensing data request}: The RSU requests that the VUEs capture images of the surrounding environment. This request message can be transmitted via the physical downlink control channel (PDCCH).
    During this process, the RSU can also transmit detailed information about tasks (e.g., the types of tasks and the format of feature vectors). 
    
    \item \textbf{Sensing feature extraction}: From the acquired sensing data (e.g., RGB image and LiDAR point cloud), the sensing feature extractor at the VUE converts the vision sensing data into the sensing feature vector.
    In the FBS block, the sensing data is divided into foreground and background regions.
    In the perceptual encoding block, task-relevant visual features are extracted from both regions using a pre-trained vision network that captures multi-scale spatial features through convolutional layers.
    After this, the continuous sensing feature vectors are mapped into VQ-VAE codewords.

    \item \textbf{Quantized sensing feature transmission}: The VUE transmits the codewords to the RSU via the physical uplink control channel (PUCCH). In particular, the VUEs transmit the codewords associated with foreground features more frequently than background features. 
    
    \item \textbf{Task execution using LMM-based command generator}: 
    After receiving the codewords, the RSU reconstructs the overall feature vectors by combining the most recently received background and current foreground features.
    The reconstructed features are then fed into an LMM-based command generator, which analyzes the vehicular environment and generates task-specific outputs.

    \item \textbf{Control signal transmission}: The RSU transmits vehicle task output through the PDCCH to the VUEs or other agents in V2X systems (e.g., traffic lights, pedestrians, or other RSUs). The control signals may include adaptive traffic signal adjustments, vehicle movement coordination, or collision avoidance commands. 
    Once the control signals are executed, QF-LMMV2X repeats steps 1)–4) to make real-time V2X decisions.
\end{enumerate}

\subsection{Feedback Overhead Analysis}
\if\mycmd1
\begin{figure*}[t]
    \centering
    \includegraphics[width=0.95\linewidth]{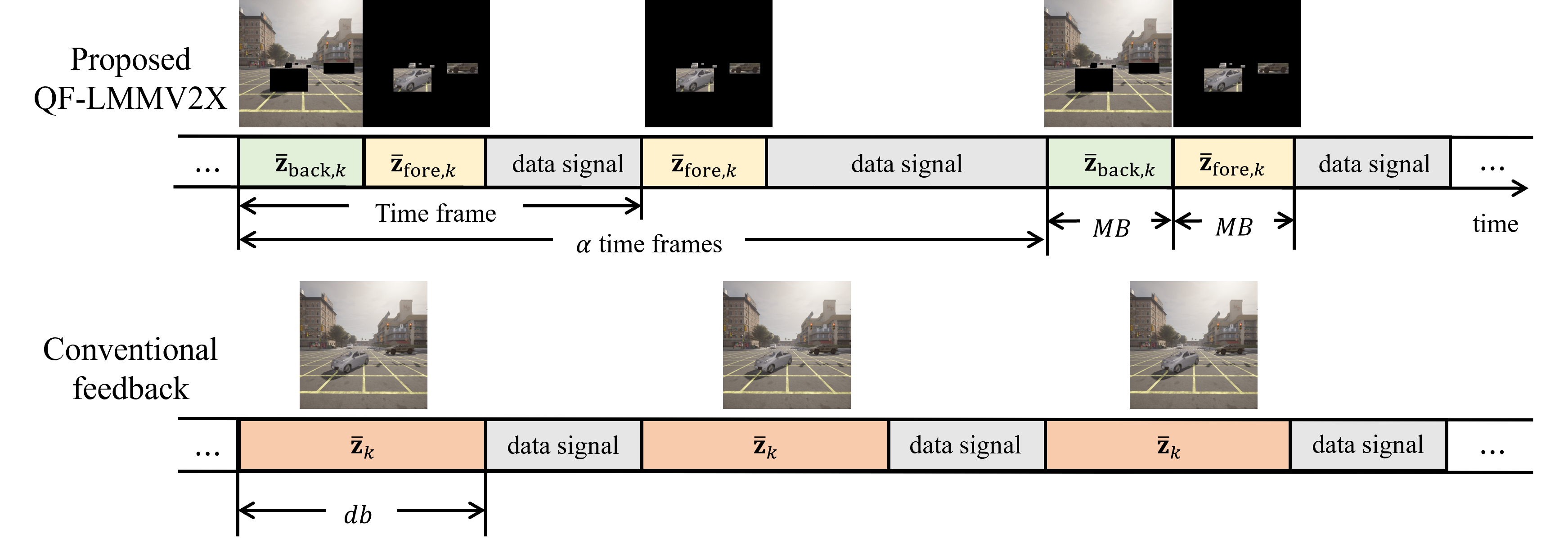}
    \caption{The timeline of sensing feature feedback.}
    \label{fig:timeline}
\end{figure*} 
\fi
To demonstrate the effectiveness of the proposed adaptive transmission strategy, we analyze the feedback overhead for foreground and background feature transmissions (see Fig. \ref{fig:timeline}).
In QF-LMMV2X, the VUEs transmit foreground features every $T_{\text{fore}}$ slot, while the background features are updated once every $\alpha T_{\text{fore}}$ slot with $\alpha \geq 1$, i.e., $T_{\text{back}} = \alpha T_{\text{fore}}$.
Consequently, during each background transmission period $T_{\text{back}}$, the feature vector $\mathbf{z}_{k,i}$ includes both foreground and background information.


Clearly, this strategy reduces the sensing feedback overhead and increases the time available for data transmission.
Unlike the conventional fixed-interval scheme, which transmits both foreground and background information in every frame, QF-LMMV2X transmits background features only once every $\alpha$ frames.
Over $\alpha$ consecutive frames, the total time spent on foreground transmission is $\alpha T_{\text{frame}}/4$, and the background transmission occupies $T_{\text{frame}}/4$.
Accordingly, the total time available for data transmission becomes $(3\alpha - 1)T_{\text{frame}}/4$, yielding a data transmission ratio of $(3\alpha - 1)/(4\alpha)$.
Compared to the conventional scheme, this yields an increase by a factor of $(3\alpha - 1)/(2\alpha)$.

The reduction in feedback can also be quantified by the compression rate, defined as the ratio between the size of the original sensing feature and that of the compressed feature:
\begin{align}
    \text{Compression rate} = \frac{1+\alpha}{2\alpha} \frac{MB}{db},
\label{3.4.1}
\end{align}
where $b$ denotes the floating-point precision of the original feature vector and $B$ denotes the quantization bits of the subvector.
The first term $(1+\alpha)/(2\alpha)$ reflects the temporal compression of transmitting background information once every $\alpha$ frames.
The second term $MB/db$ represents the bit-level compression ratio achieved by dividing the original feature vector of size $d$ (with $b$-bit precision) into $M$ subvectors, each being quantized with $B$ bits.
For example, with $d=512$, $b=32$, $M=128$, and $B=8$, we obtain $MB/db=1/16$.
In this case, each subvector is quantized using a codebook of size $2^B$. 
Since $B=8$ in the experiments, the codebook contains $2^8=256$ codewords, resulting in a tractable nearest-neighbor search per subvector. 
The computational complexity of the $\arg\min$ operation is $\mathcal{O}(2^B \cdot d/M)$, which remains practical for the considered feature dimensions.

In this way, QF-LMMV2X achieves significant feedback compression by exploiting temporal redundancy and leveraging compact vector quantization.
The resulting overhead reduction is quantitatively characterized by the compression rate.
For example, when $\alpha=2$, the compression rate is
$3/64 \approx 0.0469$, corresponding to an overall feedback
overhead reduction of approximately $95.3\%$.
Although larger values of $\alpha$ can further reduce the feedback overhead, they may also remove useful sensing information and degrade the task performance. 
Therefore, $\alpha=3$ is adopted in the main experiments as a practical trade-off between feedback overhead reduction and task accuracy.

\subsection{Complexity and Scalability Analysis}

We analyze the computational complexity and communication overhead of
QF-LMMV2X to clarify its scalability with respect to the number of
VUEs, feature dimension, and quantization parameters.

We first consider the sensing feature extraction performed at each VUE.
Let $C_{\mathrm{FE}}$ denote the fixed inference cost of the pre-trained
feature extraction networks for one VUE. Since feature extraction is
independently performed at each VUE, its computational cost is
$KC_{\mathrm{FE}}$.

Next, we analyze the complexity of VQ-VAE-based feature quantization. 
Let $d$ denote the dimension of the original feature vector and $M$ denote the number of feature subvectors. 
Assuming that the feature vector is evenly divided, each subvector has dimension $d/M$.
Since each subvector is compared with all $2^B$ codewords in the codebook, the nearest-neighbor search complexity per subvector is $\mathcal{O}(2^B d/M)$. 
Therefore, the quantization complexity per VUE is given by
\begin{equation}
\mathcal{O}\left(M \cdot 2^B \cdot \frac{d}{M}\right)
=
\mathcal{O}\left(2^B d\right).
\end{equation}
For $K$ VUEs, the overall quantization complexity scales as $\mathcal{O}(K2^B d)$. 
Thus, the quantization complexity scales
linearly with the number of VUEs and the feature dimension, while its
dependence on the quantization resolution is determined by the
codebook size $2^B$. In our implementation, we set $B=8$, resulting
in a codebook size of $2^8=256$, which makes the nearest-neighbor
search tractable.

In addition to the computational cost, the sensing feedback overhead scales linearly with the number of VUEs. 
Since each VUE transmits $M$ codeword indices, each represented by $B$ bits, the number of feedback bits per VUE is $MB$. 
Thus, the total sensing feedback overhead for $K$ VUEs is given by 
\begin{equation} 
KMB \ \text{bits}. 
\end{equation}
This is significantly lower than the $Kdb$ bits overhead required to transmit the original full-precision feature vectors. 
By transmitting compact codeword indices instead of full-precision features, QF-LMMV2X substantially reduces the communication burden.

After transmission, the quantized features received from the $K$ VUEs
are decoded and aggregated at the RSU before being fed into the
LMM-based command generator.
The dominant computational cost at the RSU arises from autoregressive LMM inference.
Following the autoregressive generation process in \eqref{2.2.1}, the attention-related inference cost scales approximately with the input token length and the number of generated tokens as
\begin{equation}
\mathcal{O}\left(N_{\mathrm{in}}^2 + N_{\mathrm{token}}N_{\mathrm{in}} + N_{\mathrm{token}}^2\right),
\end{equation}
where $N_{\mathrm{in}}$ is the number of input tokens and $N_{\mathrm{token}}$ is the number of generated output tokens. 
This expression can also be written compactly as $\mathcal{O}((N_{\mathrm{in}}+N_{\mathrm{token}})^2)$. 
Since QF-LMMV2X transmits compact semantic features rather than raw sensing data, $N_{\mathrm{in}}$ can be kept relatively small compared with the case of directly processing original high-resolution sensing data.

The complexity of the main components is summarized in Table~\ref{tab:complexity_scalability}. 
Overall, costs of feature extraction, quantization, and transmission increase linearly with the number of VUEs. 
The most computationally intensive component is the LMM-based command generation at the RSU. However, this computation is centralized and can be accelerated using modern GPUs. 
Furthermore, independent feature quantization at different VUEs and batch processing of the received features at the RSU improve hardware utilization and mitigate scalability bottlenecks in dense traffic scenarios.

\begin{table}[t]
\centering
\caption{Complexity and scalability of QF-LMMV2X.}
\label{tab:complexity_scalability}
\footnotesize
\begin{tabular}{lcc}
\hline
\textbf{Component} & \textbf{Cost / Overhead} & \textbf{Scales with} \\
\hline
Feature extraction 
& $\mathcal{O}(KC_{\mathrm{FE}})$ 
& $K$ \\

VQ-VAE quantization 
& $\mathcal{O}(K2^B d)$ 
& $K, B, d$ \\

Feature transmission 
& $KMB$ bits 
& $K, M, B$ \\

LMM generation 
& $\mathcal{O}((N_{\mathrm{in}}+N_{\mathrm{token}})^2)$ 
& $N_{\mathrm{in}}, N_{\mathrm{token}}$ \\
\hline
\end{tabular}
\end{table}

\section{Training Strategy for QF-LMMV2X}
To train QF-LMMV2X, we employ a two-step training strategy.
First, we apply LoRA, which updates only a selected subset of the LMM backbone parameters $\boldsymbol{\phi}$, to perform a lightweight domain adaptation without updating the entire parameter set.
Then, we jointly fine-tune the LMM-based VTE $\boldsymbol{\phi}_{\text{lmm}} (\subset \boldsymbol{\phi})$ of the LMM together with the perceptual encoding and quantization blocks in the sensing feature extractor. 
During the training stage, other than the LoRA parameters, the rest of the backbone parameters are frozen.
This two-step strategy balances efficiency and adaptability, thereby achieving excellent performance while reducing the computational overhead and memory cost.

\if\mycmd1
\begin{figure*}[t]
    \centering
    \includegraphics[width=0.98\linewidth]{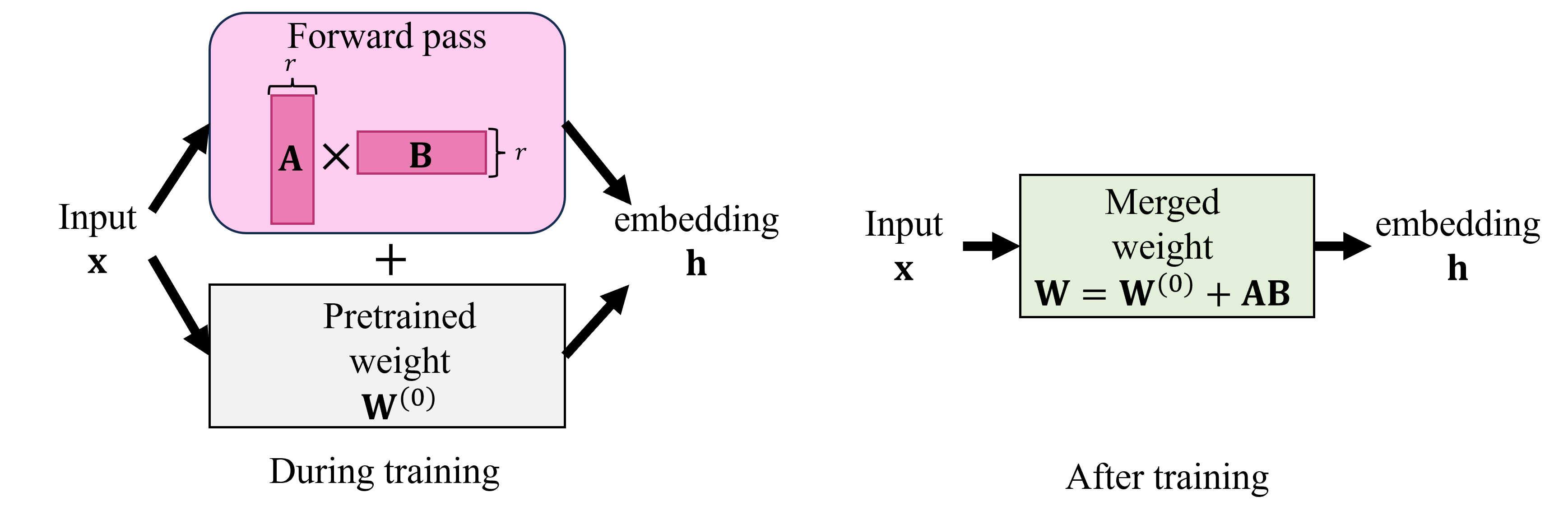}
    \caption{Illustration of the LoRA architecture for parameter-efficient fine-tuning.}
    \label{fig:lora}
\end{figure*}
\fi
\if\mycmd2
\begin{figure*}[t]
    \centering
    \includegraphics[width=0.8\linewidth]{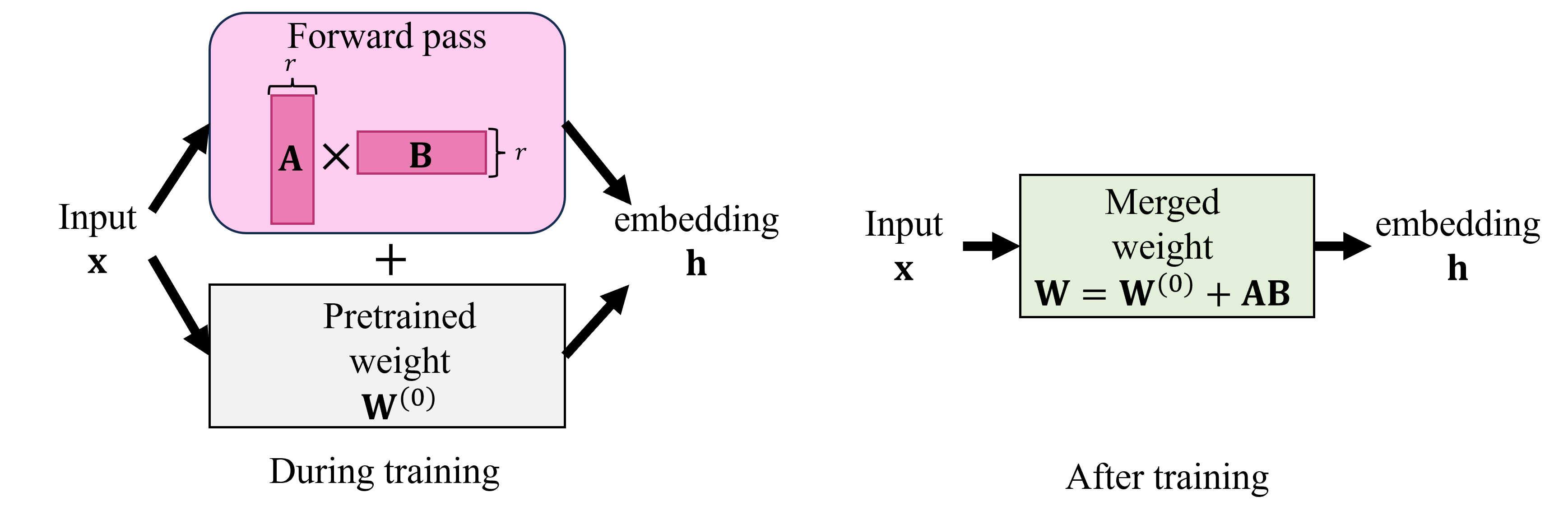}
    \caption{Illustration of the LoRA architecture for parameter-efficient fine-tuning.}
    \label{fig:lora}
\end{figure*}
\fi
\subsection{LoRA-Based Fine-Tuning of the LMM}

Fine-tuning is an essential step to convert the pre-trained LMM into the domain-specific model.
While the pre-trained models have a broad spectrum of knowledge, they often fail to handle specific vehicular tasks.
For example, the pre-trained LLaVA model excels in general image-language processing tasks such as object detection and semantic segmentation but it might not work well in predicting car accidents or optimizing traffic signals in vehicular scenarios.

In our study, we use the LoRA technique, which reduces the parameter space through low-rank adaptation \cite{Hu2021,aghajanyan2021intrinsic} (see Fig. \ref{fig:lora}). 
In this technique, the change in the set of network parameters is modeled using the product of low-rank matrices.
By updating low-rank matrices instead of all weights, LoRA improves data utilization efficiency and mitigates overfitting.

Specifically, instead of fully updating the pre-trained weights $\boldsymbol{\phi}^{(0)} \in \mathbb{R}^{p}$, LoRA updates a low-rank parameter set $\boldsymbol{\Delta}$, whose dimensionality is much smaller than that of $\boldsymbol{\phi}^{(0)}$.
LoRA applies low-rank adaptation to the selected weight matrix $\mathbf{W}^{(0)} \in \boldsymbol{\phi}^{(0)}$, such as those in the attention and feedforward projection layers, while keeping the rest of pre-trained parameters frozen.
Each target weight matrix $\mathbf{W}^{(0)}$ is updated using low-rank matrix factorization as
\begin{align}
\mathbf{W} = \mathbf{W}^{(0)} + \Delta \mathbf{W} = \mathbf{W}^{(0)} + \mathbf{A}\mathbf{B},
\end{align}
where $\mathbf{W}^{(0)}, \mathbf{W} \in \mathbb{R}^{p\times q}$, $\mathbf{A} \in \mathbb{R}^{p \times r}$, $\mathbf{B} \in \mathbb{R}^{r \times q}$, and $r \ll \min(p, q)$. $p$ and $q$ are input and output parameter dimensions, respectively.
In practice, rank $r$ is typically chosen in the range of 4 to 16, which provides a good trade-off between efficiency and adaptability to the task.
By updating only the low-rank matrices $\mathbf{A}$ and $\mathbf{B}$ during the fine-tuning, the model efficiently adapts to specific tasks without retraining the full model.

The objective function $\mathcal{L}_{\text{lmm}}(\boldsymbol{\phi})$ is defined as the negative expected log-likelihood of generating the full token sequence $\mathbf{y}$, conditioned on the input feature vectors $\{\tilde{\mathbf{z}}_k\}_{k=1}^{K}$, the prompt $\mathbf{q}$, and the previously generated tokens $\{\mathbf{y}[m]\}_{m=1}^{n-1}$:
{\footnotesize
\begin{align}
\mathcal{L}_{\text{lmm}}(\boldsymbol{\phi}) 
= -\mathbb{E}\left[
\sum_{n=1}^{N_{\text{token}}}\log P_{\boldsymbol{\phi}^{(0)}+\Delta\boldsymbol{\phi}}\left( \mathbf{y}[n]\mid\{\tilde{\mathbf{z}}_k\}_{k=1}^{K},\mathbf{q},\{\mathbf{y}[m]\}_{m=1}^{n-1}\right)\right],
\end{align}}where $\mathcal{D}$ is the training dataset and $\mathbf{y}[n]$ is the $n$-th token in the output sequence.
By minimizing $\mathcal{L}_{\text{lmm}}(\boldsymbol{\phi})$, the model can be effectively adapted to a specific task while retaining the knowledge embedded in the pre-trained parameters.
By updating only a small subset of parameters, LoRA achieves faster and more computationally efficient fine-tuning.
For example, when $p=q=512$ and $r=8$, the additional LoRA parameters are $2pr=8{,}192$ for a single projection matrix, which occupies about $3.1\%$ of the $p q = 262{,}144$ full parameters.
In V2X applications where computational resources are often limited and real-time performance is critical, LoRA offers an efficient and practical solution for task-specific adaptation of large models.

\subsection{Sequential Training of Sensing Feature Extractor and LMM Head} 
Training QF-LMMV2X is challenging because its three main components, the perceptual encoding block, the quantization block, and the LMM-based VTE block, are tightly coupled.
In fact, the quantization block relies on the encoder output and the LMM-based VTE block processes features influenced by both the encoder and the quantizer.
Consequently, naive joint training might lead to instability and convergence to suboptimal solutions.

To maintain consistency across blocks, we adopt a sequential training strategy that combines lightweight adaptation of the LMM with pipeline-level validation (see Algorithm 1).
The core idea behind the sequential training is to sequentially update the parameter sets of the three networks—the perceptual encoding block, the quantization block, and the LMM-based VTE block, to gradually improve the vehicular task performance.
After each component is optimized, its parameters are frozen to prevent interference in subsequent stages.
\if\mycmd1
\begin{algorithm}[t]
\caption{Training procedure of QF-LMMV2X with sequential and conditional updates}
\begin{algorithmic}[1]
\State \textbf{Input:} $\boldsymbol{\theta}_{\text{per}}^{(0)}$, $\boldsymbol{\theta}_{\text{qnt}}^{(0)}$, $\boldsymbol{\phi}_{\text{lmm}}^{(0)}$; learning rate $\eta$; thresholds $\epsilon, \epsilon_{\text{end}}$ 
\State \textbf{Output:} Optimized parameter sets $\boldsymbol{\theta}_{\text{per}}$, $\boldsymbol{\theta}_{\text{qnt}}$, $\boldsymbol{\phi}_{\text{lmm}}$
\State Initialize $t = 1$

\While{ $\frac{|\mathcal{L}_{\text{task}}^{(t)} - \mathcal{L}_{\text{task}}^{(t-1)}|}{|\mathcal{L}_{\text{task}}^{(t-1)}|} \geq \epsilon_{\text{end}}$}

    \State Update LMM parameter set: 
        \[
        \boldsymbol{\phi}_{\text{lmm}}^{(t+1)} =\boldsymbol{\phi}_{\text{lmm}}^{(t)} - \eta \nabla_{\boldsymbol{\phi}_{\text{lmm}}} \mathcal{L}_{\text{task}}(\boldsymbol{\theta}_{\text{per}}^{(t)}, \boldsymbol{\theta}_{\text{qnt}}^{(t)},\boldsymbol{\phi}_{\text{lmm}}^{(t)})
        \]

    \State Update and conditionally accept quantization parameter set:
        \[
        \boldsymbol{\theta}_{\text{qnt}}' =\boldsymbol{\theta}_{\text{qnt}}^{(t)} - \eta \nabla_{\boldsymbol{\theta}_{\text{qnt}}}\mathcal{L}_{\text{qnt}}(\boldsymbol{\theta}_{\text{per}}^{(t)}, \boldsymbol{\theta}_{\text{qnt}}^{(t)},\boldsymbol{\phi}_{\text{lmm}}^{(t+1)})
        \]
        \[
        \boldsymbol{\theta}_{\text{qnt}}^{(t+1)} = \begin{cases}
        \boldsymbol{\theta}_{\text{qnt}}', &\text{if }
        \mathcal{L}_{\text{task}}(\boldsymbol{\theta}_{\text{per}}^{(t)}, \boldsymbol{\theta}_{\text{qnt}}^{(t)},\boldsymbol{\phi}_{\text{lmm}}^{(t+1)})-\mathcal{L}_{\text{task}}(\boldsymbol{\theta}_{\text{per}}^{(t)}, \boldsymbol{\theta}_{\text{qnt}}', \boldsymbol{\phi}_{\text{lmm}}^{(t+1)})\geq \epsilon \\[3pt]
        \boldsymbol{\theta}_{\text{qnt}}^{(t)}, &\text{otherwise}
        \end{cases}
        \]

    \State Update and conditionally accept perceptual encoding parameter set:
        \[
        \boldsymbol{\theta}_{\text{per}}' =\boldsymbol{\theta}_{\text{per}}^{(t)} - \eta \nabla_{\boldsymbol{\theta}_{\text{per}}}\mathcal{L}_{\text{per}}(\boldsymbol{\theta}_{\text{per}}^{(t)}, \boldsymbol{\theta}_{\text{qnt}}^{(t+1)},\boldsymbol{\phi}_{\text{lmm}}^{(t+1)})
        \]
        \[
        \boldsymbol{\theta}_{\text{per}}^{(t+1)} = \begin{cases}
        \boldsymbol{\theta}_{\text{per}}', &\text{if }  \mathcal{L}_{\text{task}}(\boldsymbol{\theta}_{\text{per}}^{(t)}, \boldsymbol{\theta}_{\text{qnt}}^{(t+1)},\boldsymbol{\phi}_{\text{lmm}}^{(t+1)})-\mathcal{L}_{\text{task}}(\boldsymbol{\theta}_{\text{per}}', \boldsymbol{\theta}_{\text{qnt}}^{(t+1)},\boldsymbol{\phi}_{\text{lmm}}^{(t+1)}) \geq \epsilon \\[3pt]
        \boldsymbol{\theta}_{\text{per}}^{(t)}, &\text{otherwise}
        \end{cases}
        \]

    \State $t \gets t+1$
\EndWhile

\State \Return $\boldsymbol{\theta}_{\text{per}}^{(t)}$, $\boldsymbol{\theta}_{\text{qnt}}^{(t)}$, $\boldsymbol{\phi}_{\text{lmm}}^{(t)}$

\end{algorithmic}
\end{algorithm}
\fi
\if\mycmd2
\begin{algorithm}[t]
\caption{Training procedure of QF-LMMV2X with sequential and conditional updates}
\begin{algorithmic}[1]
\State \textbf{Input:} $\boldsymbol{\theta}_{\text{per}}^{(0)}$, $\boldsymbol{\theta}_{\text{qnt}}^{(0)}$, $\boldsymbol{\phi}_{\text{lmm}}^{(0)}$; learning rate $\eta$; thresholds $\epsilon, \epsilon_{\text{end}}$ 
\State \textbf{Output:} Optimized parameter sets $\boldsymbol{\theta}_{\text{per}}$, $\boldsymbol{\theta}_{\text{qnt}}$, $\boldsymbol{\phi}_{\text{lmm}}$
\State Initialize $t = 0$ and set $\mathcal{L}_{\mathrm{task}}^{(-1)}=-\infty$.

\While{ $t=0$ \textbf{ or } $\frac{|\mathcal{L}_{\text{task}}^{(t)} - \mathcal{L}_{\text{task}}^{(t-1)}|}{|\mathcal{L}_{\text{task}}^{(t-1)}|} \geq \epsilon_{\text{end}}$}

    \State Update LMM parameter set: 
        \[
        \boldsymbol{\phi}_{\text{lmm}}^{(t+1)} =\boldsymbol{\phi}_{\text{lmm}}^{(t)} - \eta \nabla_{\boldsymbol{\phi}_{\text{lmm}}} \mathcal{L}_{\text{task}}(\boldsymbol{\theta}_{\text{per}}^{(t)}, \boldsymbol{\theta}_{\text{qnt}}^{(t)},\boldsymbol{\phi}_{\text{lmm}}^{(t)})
        \]

    \State Update and conditionally accept quantization parameter set:
        \[
        \boldsymbol{\theta}_{\text{qnt}}' =\boldsymbol{\theta}_{\text{qnt}}^{(t)} - \eta \nabla_{\boldsymbol{\theta}_{\text{qnt}}}\mathcal{L}_{\text{qnt}}(\boldsymbol{\theta}_{\text{per}}^{(t)}, \boldsymbol{\theta}_{\text{qnt}}^{(t)},\boldsymbol{\phi}_{\text{lmm}}^{(t+1)})
        \]

    \State \text{if}  {\footnotesize$\mathcal{L}_{\text{task}}(\boldsymbol{\theta}_{\text{per}}^{(t)}, \boldsymbol{\theta}_{\text{qnt}}^{(t)},\boldsymbol{\phi}_{\text{lmm}}^{(t+1)})-\mathcal{L}_{\text{task}}(\boldsymbol{\theta}_{\text{per}}^{(t)}, \boldsymbol{\theta}_{\text{qnt}}', \boldsymbol{\phi}_{\text{lmm}}^{(t+1)})\geq \epsilon $}
    \\
    \State $\quad \quad 
    \boldsymbol{\theta}_{\text{qnt}}^{(t+1)} = \boldsymbol{\theta}_{\text{qnt}}',$
        
    \State \text{else}
    \State $\quad \quad \boldsymbol{\theta}_{\text{qnt}}^{(t+1)} = \boldsymbol{\theta}_{\text{qnt}}^{(t)},$

    \State Update and conditionally accept perceptual encoding parameter set:
        \[
        \boldsymbol{\theta}_{\text{per}}' =\boldsymbol{\theta}_{\text{per}}^{(t)} - \eta \nabla_{\boldsymbol{\theta}_{\text{per}}}\mathcal{L}_{\text{per}}(\boldsymbol{\theta}_{\text{per}}^{(t)}, \boldsymbol{\theta}_{\text{qnt}}^{(t+1)},\boldsymbol{\phi}_{\text{lmm}}^{(t+1)})
        \]
        
    \State \text{if}  {\footnotesize$\mathcal{L}_{\text{task}}(\boldsymbol{\theta}_{\text{per}}^{(t)}, \boldsymbol{\theta}_{\text{qnt}}^{(t+1)},\boldsymbol{\phi}_{\text{lmm}}^{(t+1)}) -\mathcal{L}_{\text{task}}(\boldsymbol{\theta}_{\text{per}}', \boldsymbol{\theta}_{\text{qnt}}^{(t+1)},\boldsymbol{\phi}_{\text{lmm}}^{(t+1)}) \geq \epsilon $}
    \\
    \State $\quad \quad \boldsymbol{\theta}_{\text{per}}^{(t+1)} = 
    \boldsymbol{\theta}_{\text{per}}',$
        
    \State \text{else}
    \State $\quad \quad \boldsymbol{\theta}_{\text{per}}^{(t+1)} = \boldsymbol{\theta}_{\text{per}}^{(t)},$

    \State $t \gets t+1$
\EndWhile

\State \Return $\boldsymbol{\theta}_{\text{per}}^{(t)}$, $\boldsymbol{\theta}_{\text{qnt}}^{(t)}$, $\boldsymbol{\phi}_{\text{lmm}}^{(t)}$

\end{algorithmic}
\end{algorithm}
\fi

Specifically, each iteration starts with the update of the LMM head parameters $\boldsymbol{\phi}_{\text{lmm}}$ through a gradient descent step that minimizes the task loss $\mathcal{L}_{\text{task}}$, yielding the updated set $\boldsymbol{\phi}_{\text{lmm}}^{(t+1)}$.
After fine-tuning $\boldsymbol{\phi}_{\text{lmm}}$, the quantization parameter set $\boldsymbol{\theta}_{\text{qnt}}$ is updated similarly. 
The quantization loss $\mathcal{L}_{\text{qnt}}$ is defined as the NMSE of the feature vector regularized by the task loss:
\begin{align}
    \mathcal{L}_{\text{qnt}}( \boldsymbol{\theta}_{\text{per}}, \boldsymbol{\theta}_{\text{qnt}},\boldsymbol{\phi}_{\text{lmm}}) = &\frac{1}{K}\sum_{k=1}^{K}
\frac{\|\bar{\mathbf{z}}_k-\mathbf{z}_k\|_2^2}
{\|\mathbf{z}_k\|_2^2+\epsilon_{\mathrm{n}}}\nonumber\\ &+\lambda_{\text{qnt}} \mathcal{L}_{\text{task}}( \boldsymbol{\theta}_{\text{per}}, \boldsymbol{\theta}_{\text{qnt}},\boldsymbol{\phi}_{\text{lmm}}), \label{4.2.1}
\end{align}
where $\lambda_{\text{qnt}}$ is the regularization coefficient.
The updated parameter set of the quantization block, denoted as $\boldsymbol{\theta}^{'}_{\text{qnt}}$, is computed but only accepted if there is a reduction in overall task loss $\mathcal{L}_{\text{task}}$ (see Algorithm 1, lines 6 and 7).
Next, the parameter set of perceptual encoding block $\boldsymbol{\theta}_{\text{per}}$ is updated using the perceptual encoding loss $\mathcal{L}_{\text{per}}$.
The perceptual encoding loss $\mathcal{L}_{\text{per}}$ is defined as the sum of the reconstruction error $\mathcal{L}_{\text{rec}}$ and the task loss $\mathcal{L}_{\text{task}}$:
\begin{align}
    \mathcal{L}_{\text{per}}( \boldsymbol{\theta}_{\text{per}}, \boldsymbol{\theta}_{\text{qnt}},\boldsymbol{\phi}_{\text{lmm}}) = \mathcal{L}_{\text{rec}} +\lambda_{\text{per}} \mathcal{L}_{\text{task}}( \boldsymbol{\theta}_{\text{per}}, \boldsymbol{\theta}_{\text{qnt}},\boldsymbol{\phi}_{\text{lmm}}),
\end{align}
where $\mathcal{L}_{\text{rec}} =\frac{1}{K} \sum_{k=1}^{K} \frac{||\mathbf{S}_{k}-f_{\text{rec}} (\tilde{\mathbf{z}}_{k})||_{2}^2}{||f_{\text{rec}} (\tilde{\mathbf{z}}_{k})||_{2}^2}$, $\lambda_{\text{per}}$ is the regularization coefficient and $f_{\text{rec}}$ is the reconstruction function.
We apply a stopping criterion (e.g., $\frac{|\mathcal{L}_{\text{task}}^{(t)} - \mathcal{L}_{\text{task}}^{(t-1)}|}{|\mathcal{L}_{\text{task}}^{(t-1)}|} < \epsilon_{\text{end}} $) to ensure that the parameter sets converge to stable values, where further updates yield negligible improvements\footnote{We write $\mathcal{L}_{\text{task}}^{(t)} \equiv \mathcal{L}_{\text{task}}(\boldsymbol{\theta}_{\text{per}}^{(t)}, \boldsymbol{\theta}_{\text{qnt}}^{(t)}, \boldsymbol{\phi}_{\text{lmm}}^{(t)})$ for brevity.}.

\if\mycmd1
\begin{figure*}[t] 
\centering 
\includegraphics[width=1\linewidth]{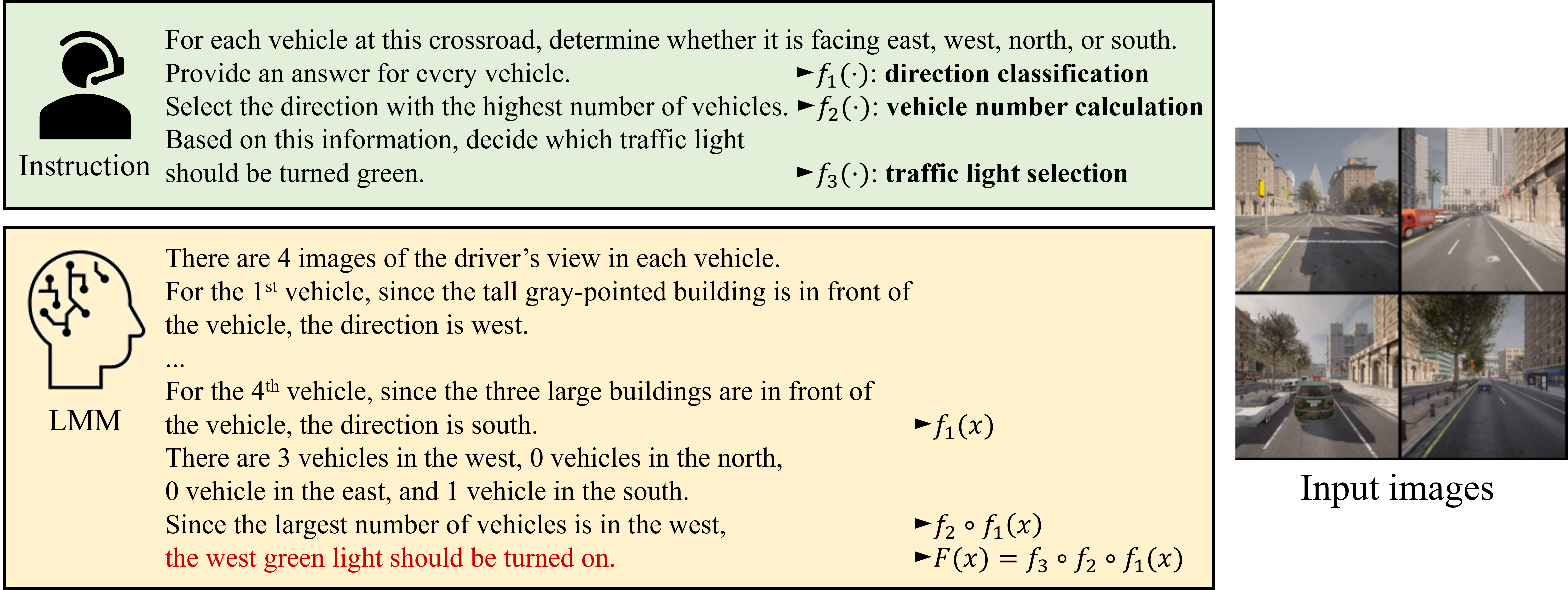}
\caption{A prompt example for LMM-based traffic signal control.}
\label{fig:prompt}
\end{figure*}
\fi
\if\mycmd2
\begin{figure*}[t] 
\centering 
\includegraphics[width=0.9\linewidth]{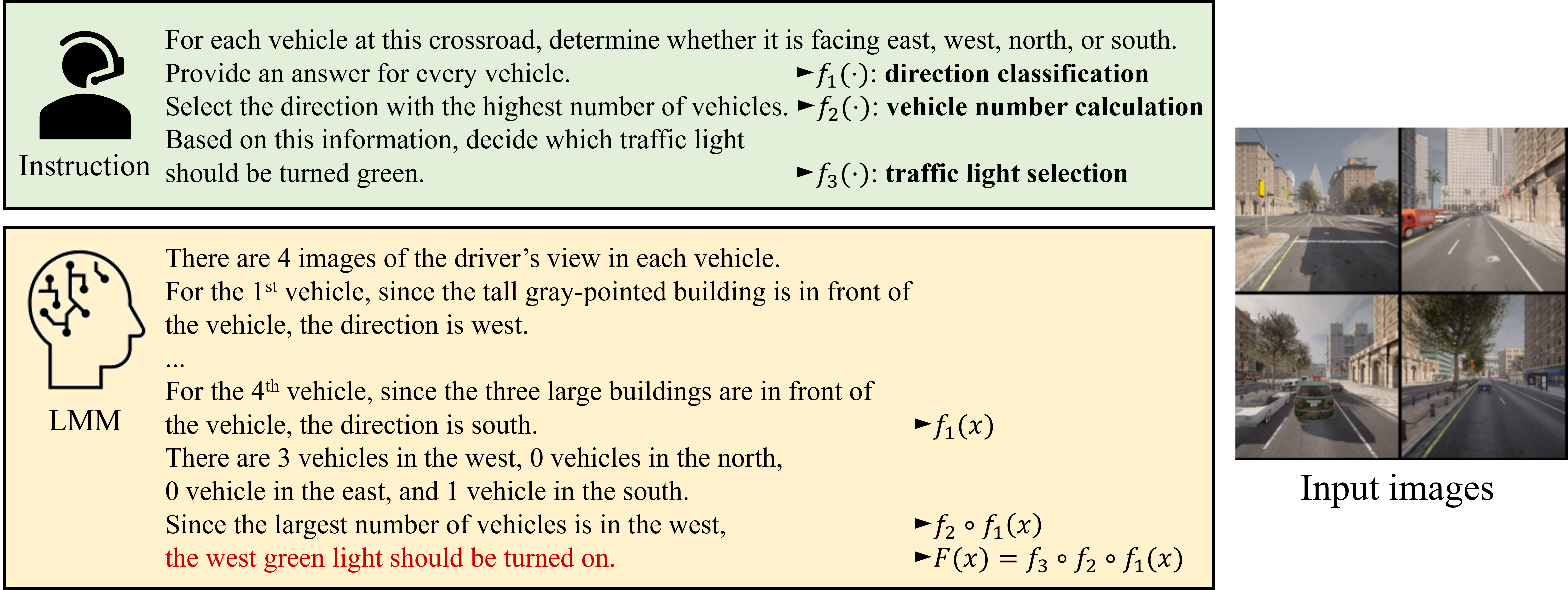}
\caption{A prompt example for LMM-based traffic signal control.}
\label{fig:prompt}
\end{figure*}
\vspace{-1em}
\fi

\subsection{Prompt Engineering in QF-LMMV2X}
Prompt engineering is the process of formulating input prompts that embed task-relevant information and context to guide LMMs toward desired behaviors~\cite{strobelt2022interactive,bach2022promptsource}.
By incorporating the prompt engineering, QF-LMMV2X enhances task execution and adaptability.
Specifically, as shown in Fig.~\ref{fig:prompt}, we employ a chain-of-thought (CoT) prompting method, which guides the LMM through step-by-step reasoning\cite{wei2022chain}.
For example, when determining the optimal traffic signal at a busy intersection, the task can be decomposed into simple and manageable steps by providing QF-LMMV2X with specific instructions such as \textit{“1) detect the vehicles waiting at the crossroad, 2) count the number of vehicles on each side of the crossroad, and 3) find the side that has the largest number of queued vehicles”}.
At each step, the model produces an intermediate answer (e.g., a list of detected vehicles or the count on each side), which then becomes the input for the next step. 
After chaining all subtasks, QF-LMMV2X integrates the results to infer the optimal traffic signal. 

\section{Numerical Results}

\if\mycmd1
\begin{figure}[t] 
\centering 
    \includegraphics[width=0.9\linewidth]{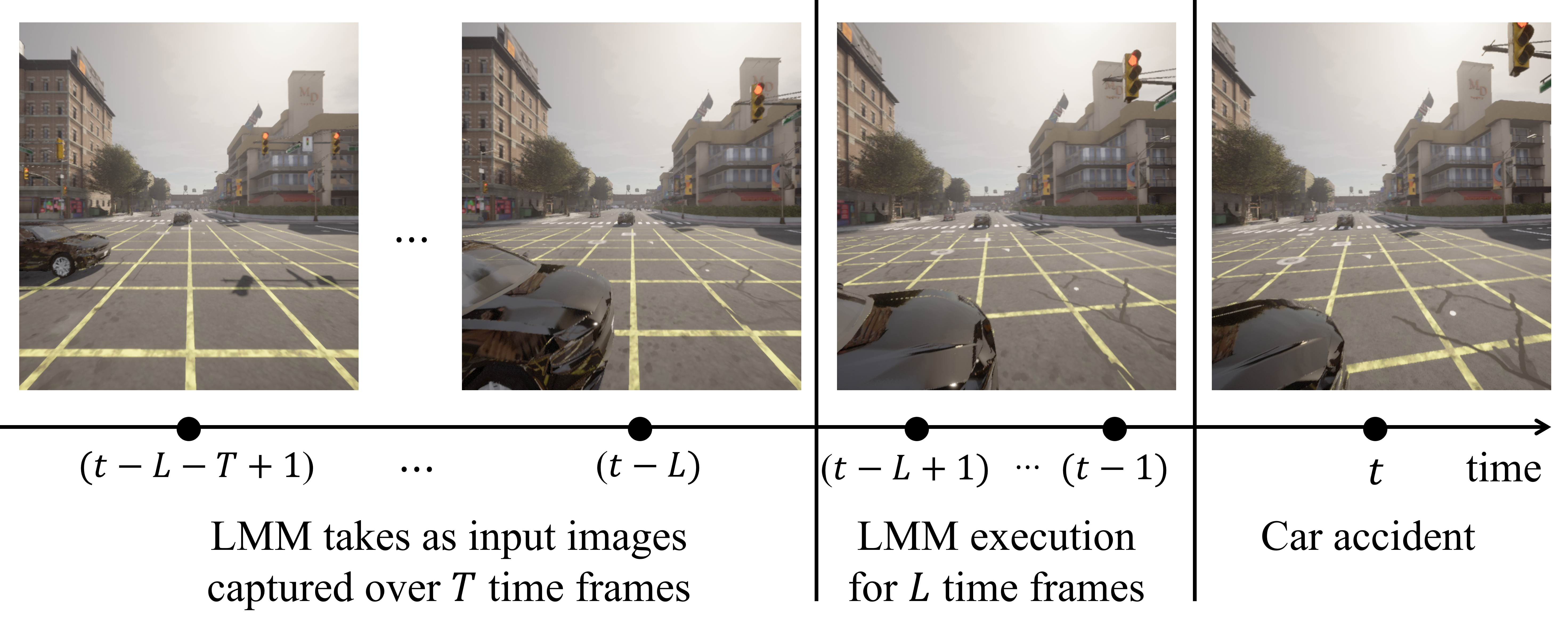}
    \caption{Visualization of car accident prediction.}
    \label{fig:caraccident}
\end{figure}
\fi

\subsection{Simulation Setup}
In our simulations, we consider QF-LMMV2X systems where the RSU is installed at the corner of the intersection.
The intersection area is set to $100\,\text{m} \times 100\,\text{m}$.
A lane width is set to $20\,\text{m}$ and 80$\sim$200 VUEs are navigated in this area.
To fine-tune the pre-trained TinyLLaVA-3.1B model, we generated 50,000 driver-view video samples using the CARLA simulator, a cyber-physical simulation engine specialized for autonomous driving simulations \cite{Dosovitskiy2017,kim2022massive}.
To construct driver-view sensing features, we use image data generated from the CARLA simulator. 
Since the proposed framework is modality-agnostic, LiDAR, radar, or other sensor modalities can also be integrated by slightly modifying feature encoders and reconstruction networks.
For our simulation, we use a system equipped with an Intel Xeon Gold 6326 CPU (16 cores) and NVIDIA L40S GPUs (48\,GB VRAM).
The number of subvectors is set to $M = 128$ and the size of the original feature vector is set to $d = 512$.
We set $\epsilon_{\mathrm{n}}=10^{-2}$ to ensure numerical stability.
Also, the floating-point precision and the quantization bits of the subvector are set to $b=32$ and $B=8$, respectively, and the ratio between the foreground and background intervals is set to $\alpha = 3$.


In this paper, we demonstrate the effectiveness of the proposed QF-LMMV2X framework through two representative vehicular tasks: car accident prediction and traffic signal control.
These tasks are critical in V2X communication due to their direct impact on traffic efficiency, safety, and proactive response mechanisms.
The explanations for the specific tasks are as follows.

\begin{itemize}
    \item Car accident prediction:
    an aim of this task is to forecast potential road accidents based on prior sensing information from the VUEs.
    In particular, the RSU collects the sequence of sensing feature vectors from time $t-T-L+1$ to $t-L$ and predicts the probability of a car accident at time $t$ (see Fig. \ref{fig:caraccident}).
    If a collision is predicted, the RSU immediately transmits warning alarms or control signals to the VUEs, triggering automatic braking or lane correction.
    In this simulation, we set the input size of the sensing feature sequence to $T=5$ and the TTC to $L=3$, respectively.
    In the car accident prediction, we use the binary cross-entropy-based loss
    \begin{align}
    \mathcal{L}_{\text{task-caracc}}
    = - \frac{1}{K} \sum_{k=1}^{K} \Big[ y_k^t \log(\hat{y}_k^t) + (1 - y_k^t) \log(1 - \hat{y}_k^t) \Big],
    \end{align}
    where $y_k^t \in \{0,1\}$ is the ground-truth label of the $k$-th sample, and $\hat{y}_k^t\in [0,1]$ is the predicted probability of accident occurrence.

\if\mycmd1 
\begin{figure}[t] 
\centering 
\includegraphics[width=0.65\linewidth]{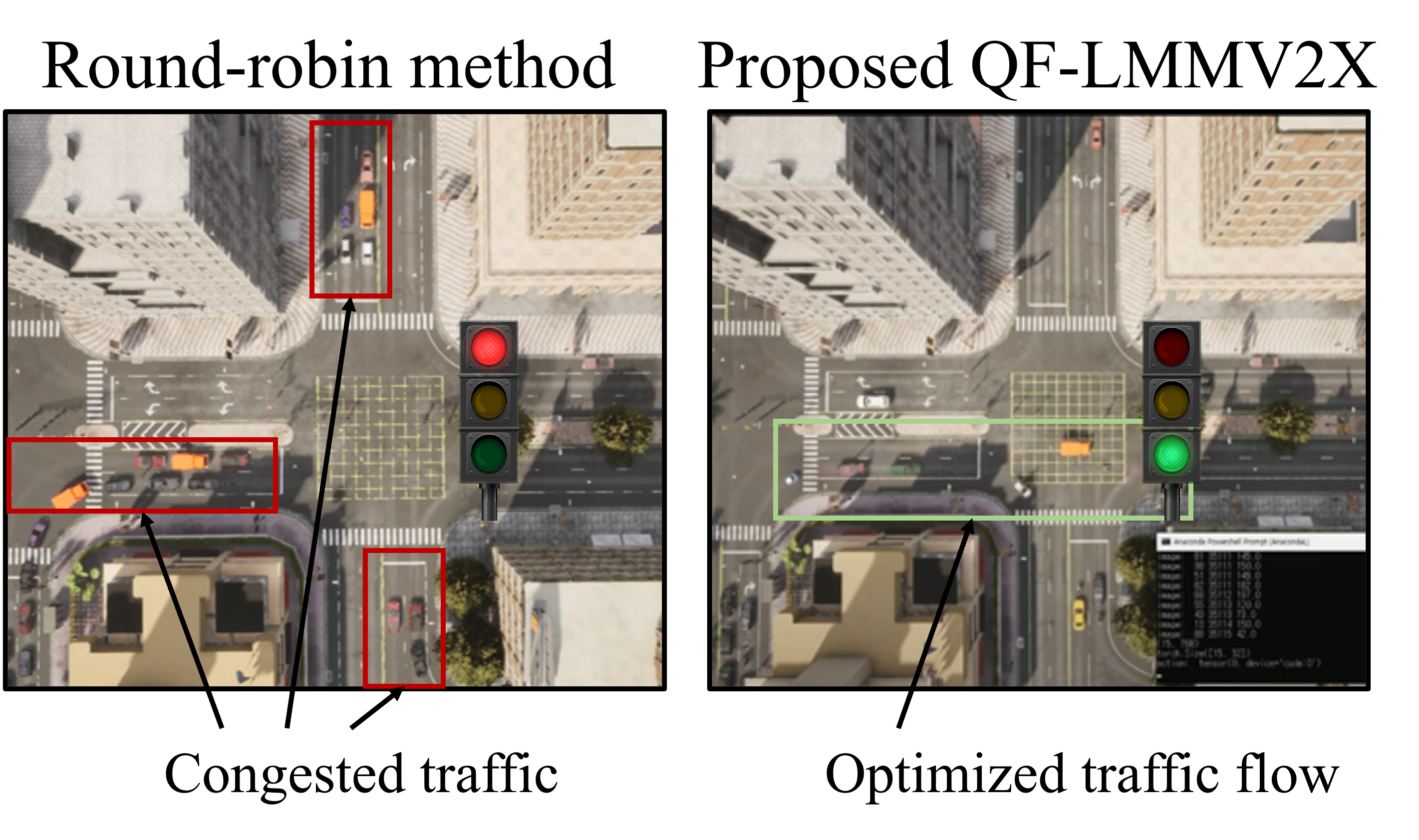}
\caption{Visualization of traffic signal control (a) round-robin method and (b) proposed QF-LMMV2X in CARLA.}
\label{fig:TSC}
\end{figure}
\fi

\if\mycmd2 
\begin{figure}[t] 
\centering 
\includegraphics[width=0.9\linewidth]{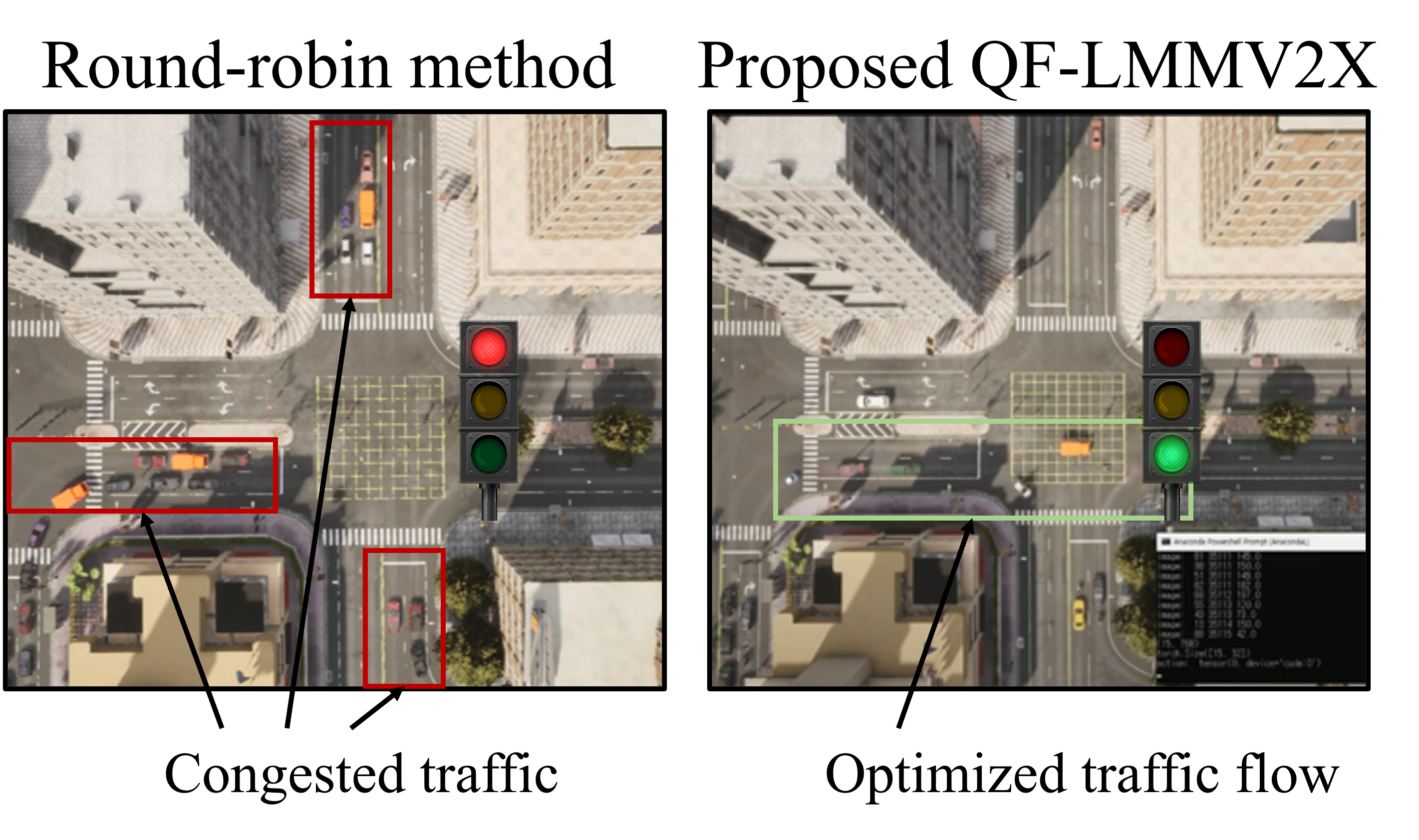}
\caption{Visualization of traffic signal control (a) round-robin method and (b) proposed QF-LMMV2X in CARLA.}
\label{fig:TSC}
\end{figure}
\fi
\begin{figure}[t] \centering \includegraphics[width=0.95\linewidth]{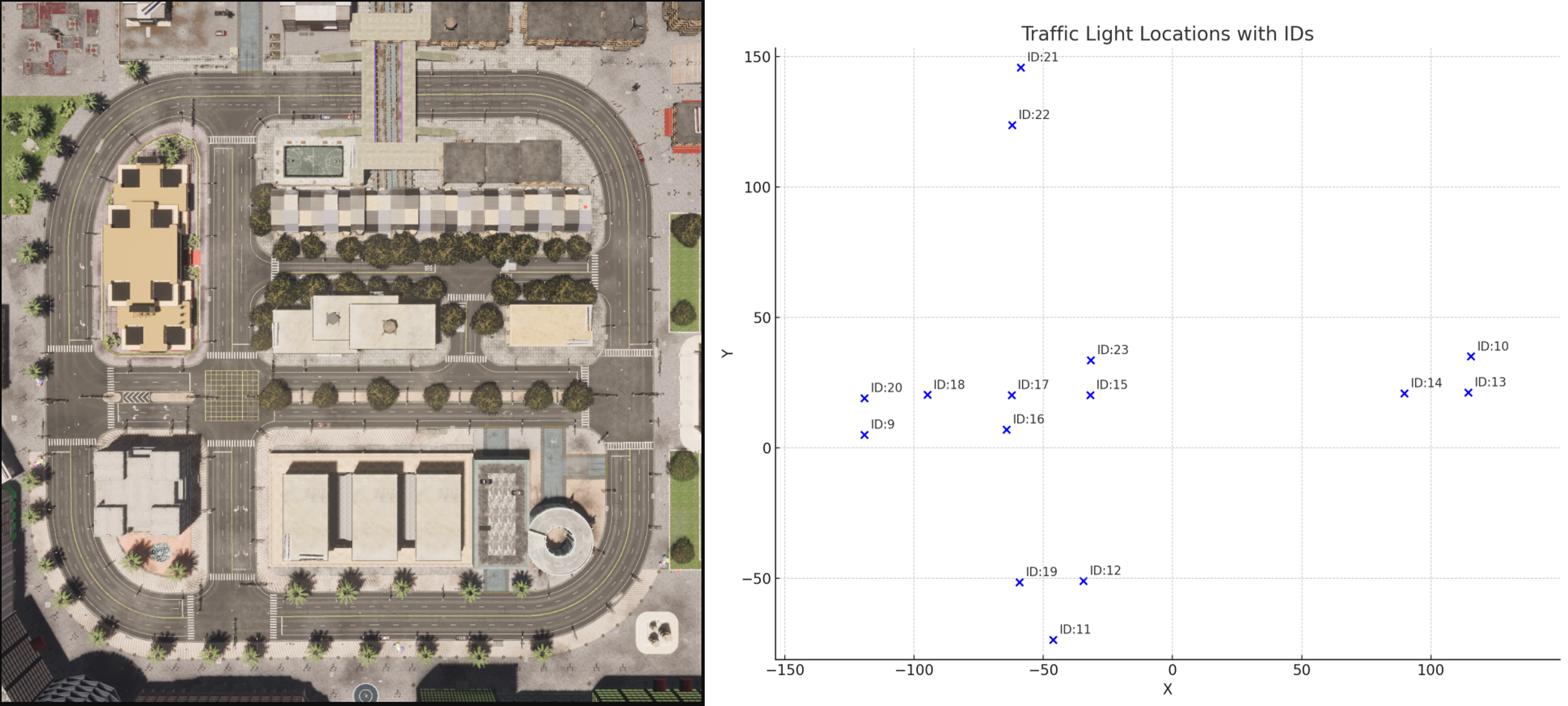} \caption{CARLA-based simulation environment (Left: urban map of the considered scenario, Right: intersection traffic light layout).} \label{fig:carlamap} \end{figure}
    As a benchmark for car accident prediction, we use \textit{forward collision avoidance (FCA)}, a common method in autonomous driving and advanced driver-assistance systems (ADAS) \cite{lee2005evaluation}.
    FCA continuously monitors the distance to obstacles and vehicles with onboard radar, a forward-facing camera, and (optionally) LiDAR.
    When an object approaches within a predefined threshold distance, the FCA system alerts the driver.
    
    \item Traffic signal control: 
    an aim of this task is to minimize the traffic latency of vehicles passing through the intersection. 
    By adaptively managing the traffic lights at intersections, the traffic flow can be optimized (see Fig.~\ref{fig:TSC} and Fig.~\ref{fig:carlamap}).
    The RSU monitors traffic conditions and selects an appropriate traffic light state in real time.
    In this paper, we assume that the RSU selects one of four candidate states: west green, east green, north green, and south green.
    As a loss function for the traffic signal control task, we exploit the average vehicle speed of all vehicles in the intersection (higher speed implies better traffic flow):
    \begin{align}
        \mathcal{L}_{\text{task-tsc}} =  -\frac{1}{TK} \sum_{t=1}^{T} \sum_{k=1}^{K} v_k^{t}, 
    \end{align}
    where $v_k^{t}$ is the velocity of the $k$-th vehicle at the $t$-th time frame.
    We compare the average vehicle speed performance of the proposed QF-LMMV2X with three baseline schemes: 1) convolutional neural network (CNN)-based scheme, which uses the CNN at the RSU for the traffic control\cite{10533619}, 2) LMM-RSUview scheme where the LMM in the RSU uses the captured top-view images of the road in the intersection to control the traffic lights \cite{LLMtopview}, and 3) round-robin scheme that repeats the fixed traffic signal sequence with equal time intervals\cite{wei2018intellilight}. Note that there is no feedback of the sensing information from the VUE to the RSU in the LMM-RSUview scheme.

\end{itemize}

\subsection{Simulation Results}
\if\mycmd1
    \def\simfig{0.6}
\else 
    \def\simfig{1}
\fi

\begin{figure}[t] 
\centering 
    \includegraphics[width=\simfig \linewidth]{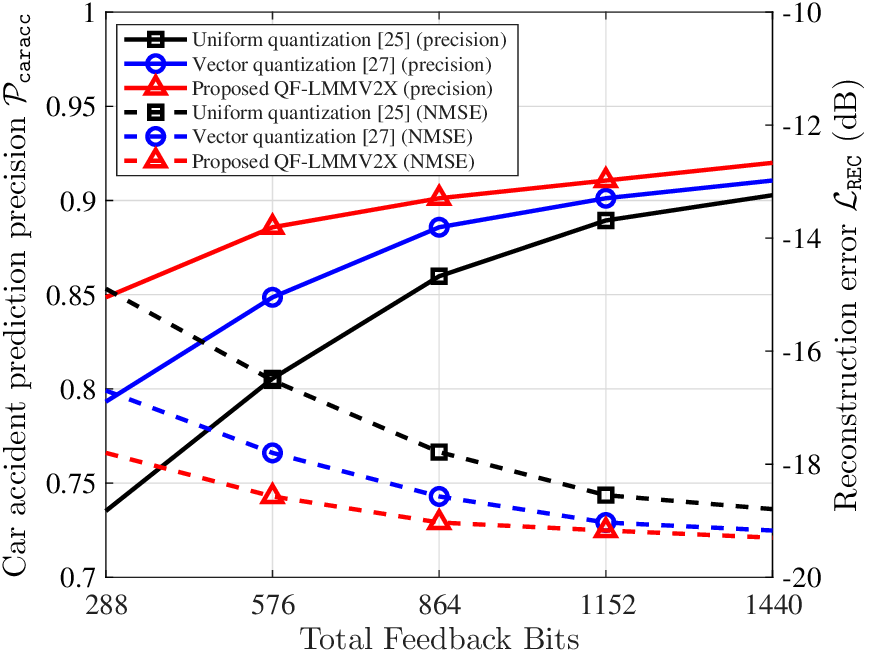}
    \caption{Accident-prediction precision (left y-axis) and image reconstruction NMSE (right y-axis) as a function of the number of total feedback bits.}
    \label{sim:predNMSE_fb}
\end{figure}

In Fig.~\ref{sim:predNMSE_fb}, we present the accident-prediction precision (left y-axis) and the image reconstruction error $\mathcal{L}_{\text{rec}}$ (right y-axis) as a function of the total number of feedback bits.
The precision $\mathcal{P}_{\text{caracc}}$ is defined as $\mathcal{P}_{\text{caracc}} = \frac{\text{TP}}{\text{TP} + \text{FP}}$, where TP (true positives) denotes the number of correctly predicted accidents and FP (false positives) denotes the number of incorrectly predicted accidents. We observe that $\mathcal{P}_{\text{caracc}}$ increases with the feedback budget and the proposed scheme consistently achieves higher precision than the baseline schemes across all feedback regimes. 
This trend indicates that improved reconstruction fidelity leads to more accurate environment perception at the RSU, thereby improving the reliability of LMM-based accident prediction.
At the same time, the quantization NMSE decreases as the number of feedback bits increases, particularly for the proposed QF-LMMV2X scheme incorporating VQ-VAE.
When compared to the uniform quantization technique, VQ-VAE provides lower distortion across all bit levels.
This is because VQ-VAE adapts its codebook to the empirical distribution of the input feature vectors, allocating more codewords to high-density regions of the feature space. Such adaptive quantization minimizes the reconstruction error, preserving task-relevant variations even under tight bit budgets.
This result confirms that quantization quality is not only related to signal-level reconstruction accuracy but also directly affects the end-task performance of the LMM-based decision-making process.

\begin{figure}[t] 
    \centering 
    \includegraphics[width=\simfig \linewidth]{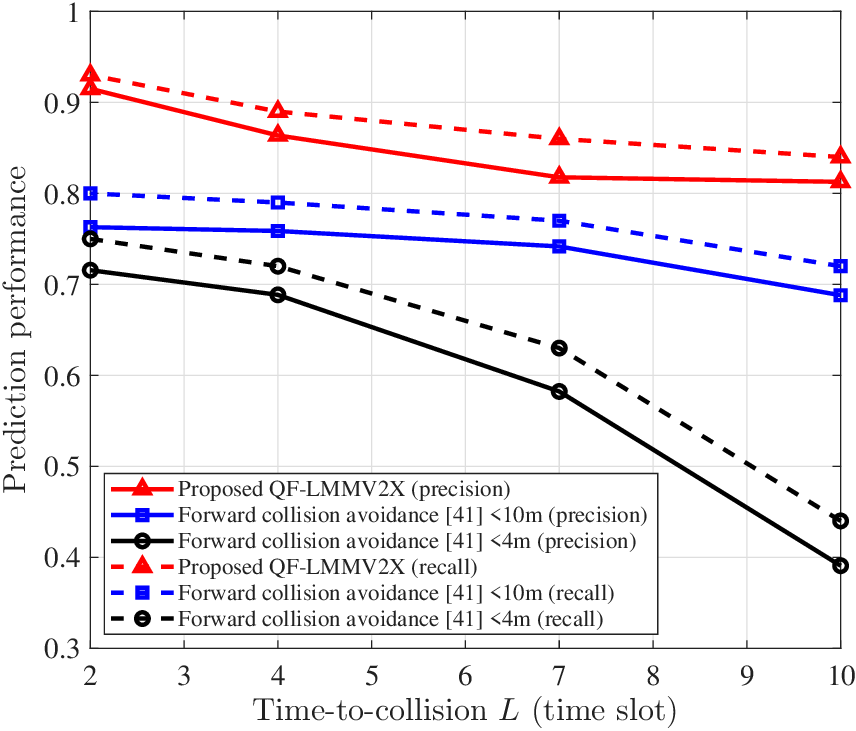}
    \caption{Accident-prediction performance (precision and recall) as a function of TTC.}
    \label{sim:pred_TTC}
    \vspace{-1em}
\end{figure}

In Fig.~\ref{sim:pred_TTC}, we evaluate the accident-prediction performance as a function of TTC $L$ in terms of precision and recall.
We observe that QF-LMMV2X achieves high precision and recall in predicting accidents across all TTC regimes.
For example, when $L=7$, the proposed QF-LMMV2X achieves a 25\% improvement in prediction precision over the FCA method with a threshold distance of $4$ meters. 
This improvement occurs since the LMM in the RSU can accurately assess road conditions by integrating sensing data from multiple VUE perspectives.
We observe that as the TTC increases, the FCA method experiences a sharp drop in prediction performance, while QF-LMMV2X exhibits only a slight reduction. 
This robustness is because the LMM can accurately predict future task outputs by capturing temporal correlations from historical detection data.

\begin{figure}[t]
\centering
\includegraphics[width=\simfig \linewidth]{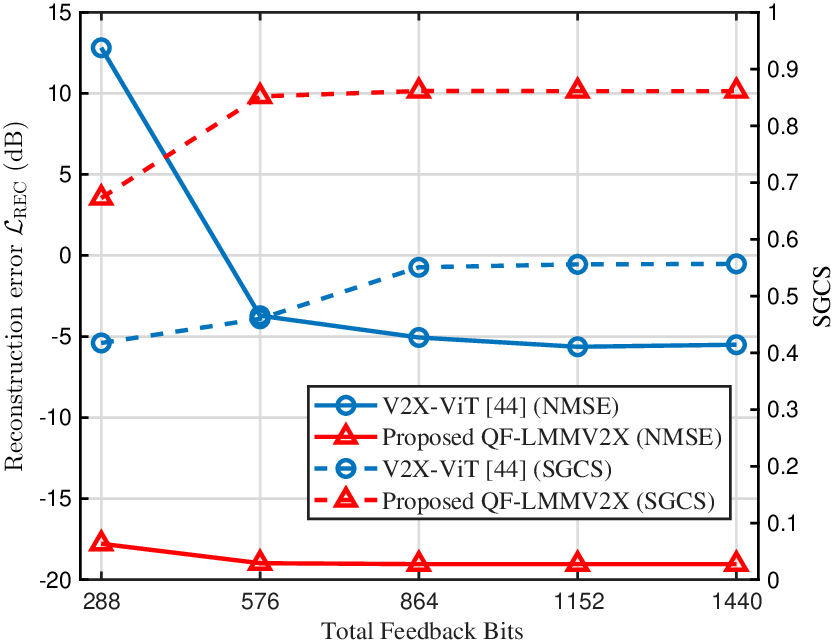}
\caption{Reconstruction performance comparison between the proposed QF-LMMV2X framework and the V2X-ViT baseline as a function of the total feedback bits. The left axis shows NMSE, while the right axis shows SGCS.}
\label{fig:comparison_v2x_vit}
\end{figure}

In Fig.~\ref{fig:comparison_v2x_vit}, we evaluate the reconstruction performance of transmitted sensing features as a function of the total feedback bits. We compare the proposed QF-LMMV2X framework with the cooperative perception baseline \textit{V2X-ViT}~\cite{XuV2XViT2022} under an image reconstruction setting, where intermediate features are quantized and transmitted from VUEs to the RSU. 
The reconstruction quality is measured in terms of image reconstruction NMSE and the squared generalized cosine similarity (SGCS)~\cite{3gpp_tr38843}. 
We observe that the proposed QF-LMMV2X consistently outperforms \textit{V2X-ViT} across all feedback bit budgets. 
For example, QF-LMMV2X achieves approximately $13$$\sim$$14$\,dB lower NMSE, and the SGCS improves from about $0.55$ to $0.86$, indicating substantial gains in both reconstruction fidelity and semantic consistency.
This performance gain is attributed to the proposed quantization-aware design.
The \textit{V2X-ViT} framework does not explicitly consider quantization effects and is therefore vulnerable to  quantization noise under limited bit budgets. 
In contrast, QF-LMMV2X incorporates quantization-aware representation learning, which improves the robustness of reconstruction at both signal-level details and semantic structures. 
Clearly, these results highlight the importance of quantization-aware feature design for practical V2X systems.

\begin{figure}[t] 
\centering 
\includegraphics[width=\simfig \linewidth]{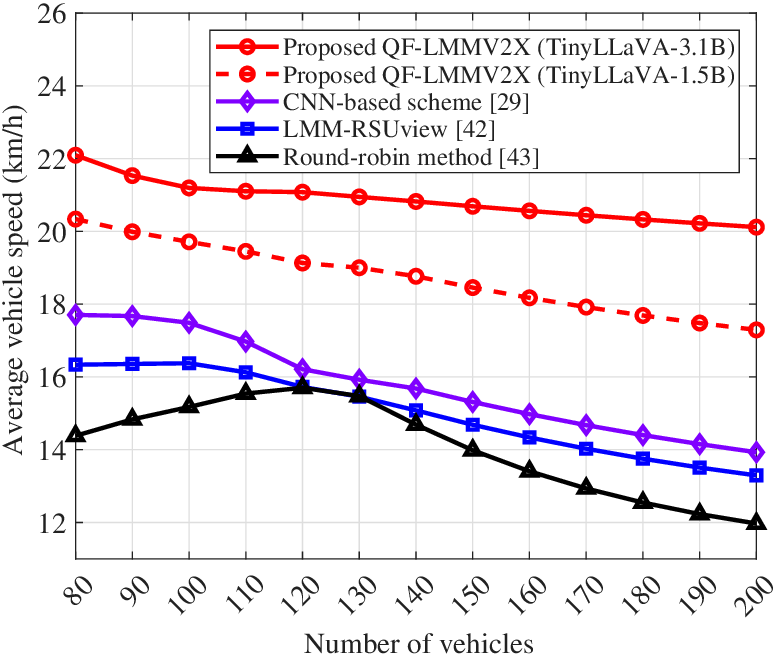}
\caption{Average vehicle speed as a function of the number of vehicles.}
\label{result_NUM}
\vspace{-1em}
\end{figure}

\begin{figure}[t] 
\centering 
\includegraphics[width=\simfig \linewidth]{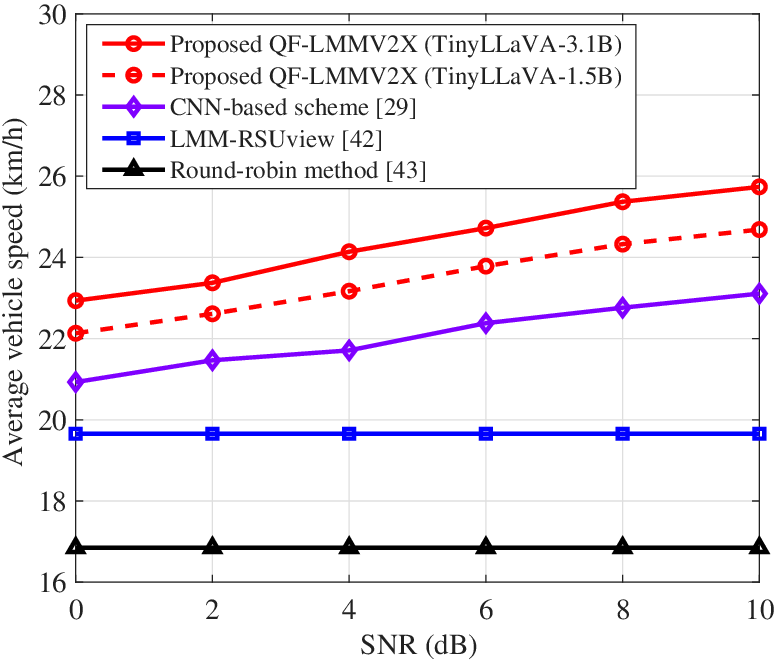}
\caption{Average vehicle speed as a function of SNR.}
\label{result_SNR}
\end{figure}
\begin{table}[t]
\centering
\caption{Command generation latency (ms) of LMM-based models for the accident prediction task.}
\label{tab:latency}
\begin{tabular}{lccc}
\hline
\textbf{Model} & \textbf{RTX 3070} & \textbf{RTX A5000} & \textbf{L40S} \\
\hline
TinyLLaVA-3.1B & 92  & 26 & 17 \\
LLaVA-7B       & N/A & 43 & 28 \\
\hline
\end{tabular}
\end{table}

In Fig.~\ref{result_NUM}, we plot the average speed of the VUEs as a function of the number of vehicles at the intersection in the traffic signal control task. 
We observe that the proposed QF-LMMV2X significantly outperforms the conventional traffic control schemes. 
For example, when the number of vehicles is $80$, QF-LMMV2X achieves more than a $54\%$ average speed improvement over the round-robin scheme. This is not surprising because QF-LMMV2X identifies the traffic situation by analyzing the sensing data and controls the traffic signals to reduce traffic congestion. 
Even compared to the LMM-RSUview scheme, the vehicle speed gain of QF-LMMV2X is more than $35\%$. 
This is because, in the LMM-RSUview scheme, traffic signal control relies solely on a single-view image captured by the RSU.
Note that the RSUs are mounted on traffic lights (typically several meters above the ground), so the image captured by the RSU can be easily obstructed by tall vehicles, such as trucks and buses. 
Further, since the RSU captures the image in a fixed direction, its field of view cannot capture fine details in the corner areas or dead zones. 
In contrast, since multi-view images captured by all VUEs are delivered to the RSU, QF-LMMV2X can well understand the overall intersection states and generate reliable control commands.

To evaluate the impact of the signal-to-noise ratio (SNR) on traffic signal control performance, we measure the average vehicle speed as a function of the received SNR (see Fig.~\ref{result_SNR}).
Since the sensing information used for traffic signal control is transmitted from the VUEs to the RSU over the VUE-RSU link, performance degradation under low SNR conditions is a major concern.
For instance, the received SNR can degrade when the VUE is far from the RSU or in dense urban environments.
In Fig. \ref{result_SNR}, we observe that QF-LMMV2X outperforms the benchmark schemes in all SNR regimes. 
For example, even in low SNR conditions (e.g., $\text{SNR}=0\,$dB), QF-LMMV2X achieves speed gains of $17\%$ and $36\%$ compared to the LMM-RSUview scheme and the round-robin scheme, respectively.
This improvement is attributed to the robustness of VQ-VAE in reconstructing noisy and quantized sensing features from the VUEs.

Since the latency is a critical factor for safety-critical V2X applications, we further analyze the end-to-end (E2E) latency of the proposed framework.
The overall E2E latency can be decomposed as
\[
\begin{aligned}
\text{E2E latency} &=
\underbrace{\text{Feature extraction latency}}_{\text{Input processing}} + \underbrace{\text{Transfer latency}}_{\text{Sensing data transfer}} \\
&\quad + \underbrace{\text{Command generation latency}}_{\text{Token generation}}.
\end{aligned}
\]
The feature extraction latency, mainly consisting of CNN-based feature extraction, is typically 1$\sim$10 ms on modern GPUs. 
The transfer latency is relatively small (less than 4 ms) compared to the command generation latency due to the compact feature representation. 
Specifically, assuming an uplink rate in the range of 0.25$\sim$25 Mbps as suggested in \cite{V2Xtutorial}, the transmission delay for a 1 kbit feature vector is approximately $\frac{1\,\text{kbit}}{0.25\sim25\,\text{Mbps}} \approx 0.04\sim4\,\text{ms}$.
Table~\ref{tab:latency} summarizes the measured decoder (LMM inference) latency of the proposed framework.
Commodity GPUs such as the RTX 3070 exhibit higher command generation latency due to their limited computational capabilities\footnote{N/A indicates that the model cannot be executed on RTX 3070 due to memory constraints.}. 
In contrast, modern GPUs such as RTX A5000 and NVIDIA L40S achieve command generation latency in the range of 17$\sim$43 ms through mixed-precision acceleration (e.g., FP16/BF16) and optimized Transformer inference.
Combining these components, the overall E2E latency is approximately 18$\sim$57 ms, which satisfies typical latency requirements for safety-critical V2X applications (e.g., emergency braking $<150$ ms and platooning $<100$ ms).

\begin{table}[t]
\centering
\caption{Performance comparison under dense traffic conditions (200 vehicles).}
\label{tab:dense_result}
\begin{tabular}{lcc}
\hline
\textbf{Scheme} & \textbf{Avg speed (m/s)} & \textbf{Avg wait time (s)} \\
\hline
Round-robin & 1.87 & 31.52 \\
LMM-based control & 2.05 (+9.63\%) & 17.94 (-43.1\%) \\
\hline
\end{tabular}
\end{table}

To evaluate scalability, we extend the traffic signal control experiments to dense urban scenarios with 200 vehicles.
In the updated setting, vehicles are distributed across a five-intersection map. 
Each traffic light is equipped with an RSU that monitors local traffic conditions (e.g., the number of nearby vehicles), and a central server aggregates this information to coordinate traffic signal control of all intersections.
The performance comparison is summarized in Table~\ref{tab:dense_result}.
Compared to the round-robin baseline, the proposed LMM-based controller improves the average vehicle speed from 1.87~m/s to 2.05~m/s (+9.63\%) and reduces the average waiting time from 31.52~s to 17.94~s (–43.1\%).
Although the absolute speed decreases due to increased congestion, the relative performance gain becomes more pronounced, demonstrating the scalability of QF-LMMV2X under dense traffic conditions.

\section{Conclusions}
In this paper, we proposed a novel V2X communication framework, QF-LMMV2X, that leverages a state-of-the-art LMM to interpret multimodal sensing data and make decisions for diverse vehicular tasks.
The key idea of the proposed QF-LMMV2X is to extract high-level semantic features from sensing data and quantize the extracted features using VQ-VAE so that only compact representations are fed back to the RSU.
By transmitting only quantized semantic features, QF-LMMV2X mitigates the feedback bottleneck and makes intelligent traffic management feasible in future networks.
From the simulation results, we demonstrated that the proposed QF-LMMV2X achieves 25\% improvement in car accident prediction precision over conventional FCA schemes. 
We also demonstrated 54\% average vehicular speed improvement in adaptive traffic signal control task compared to conventional schemes.

While we demonstrated that the proposed QF-LMMV2X framework is promising, there are several issues requiring further investigation.

\begin{itemize}

\item \textbf{Simulation-based evaluation:}
The current study relies mainly on the CARLA simulation platform. Although the CARLA platform provides controlled and reproducible multimodal sensing scenarios, simulation environments cannot fully capture real-world conditions such as wireless channel variability, hardware constraints, and environmental dynamics. Future work will include field tests using RSUs and VUEs.

\item \textbf{Security and robustness considerations:}
This work does not explicitly address security aspects of semantic-aware V2X communication. In safety-critical systems, potential vulnerabilities include adversarial perturbations, spoofing or replay attacks, as well as model-level weaknesses in LMM-based inference. Although a comprehensive security framework is beyond the scope of this paper, future work will focus on incorporating integrity protection, enhancing adversarial robustness, and developing anomaly detection mechanisms to ensure secure and reliable deployment.

\item \textbf{Robustness under challenging conditions:}
The robustness of the proposed system under challenging sensing conditions has not been comprehensively evaluated. In practical environments, sensor measurements can be degraded by occlusions, sensor failures, and adverse weather conditions such as rain or fog. In this case, multi-agent V2X cooperation can help mitigate occlusions through complementary viewpoints. A systematic evaluation under such conditions will be interesting future research.

\item \textbf{Extended cooperative applications:}
Extending the proposed framework to support a wider range of cooperative perception and decision-making tasks, such as multi-intersection traffic coordination and collaborative autonomous driving, is another promising direction.
\end{itemize}

\bibliography{references}

\end{document}